\documentclass[aps,pra,reprint,english,
superscriptaddress,floatfix,longbibliography,nofootinbib]{revtex4-2}

\usepackage[T1]{fontenc}
\usepackage{lmodern,amsmath,amssymb,graphicx,booktabs,microtype}
\usepackage[colorlinks=true,linkcolor=blue,citecolor=blue,urlcolor=blue]{hyperref}
\usepackage{orcidlink}

\newcommand{\eps}{\varepsilon}
\newcommand{\PLZ}{P_{\mathrm{LZ}}}
\newcommand{\ii}{\mathrm{i}}
\newcommand{\dd}{\mathrm{d}}
\newcommand{\cU}{\mathcal{U}}

\begin{document}

\title{Calibration tolerance for a counterdiabatic Landau--Zener sweep}

\author{A.~V. Flegel\,\orcidlink{0000-0003-1571-0745}}
\email{flegel@cs.vsu.ru}
\affiliation{Department of Physics, Voronezh State University, Voronezh 394018, Russia}

\author{Liang-Wen Pi\,\orcidlink{0000-0002-0430-1623}}
\email{lwpi@opt.ac.cn}
\affiliation{State Key Laboratory of Ultrafast Optical Science and Technology, Xi'an Institute of Optics and Precision Mechanics, Chinese Academy of Sciences, Xi'an, 710119, China}

\author{M.~V. Frolov\,\orcidlink{0000-0001-6651-4619}}
\email{frolov@phys.vsu.ru}
\affiliation{Department of Physics, Voronezh State University, Voronezh 394018, Russia}
\affiliation{A.V. Gaponov-Grekhov Institute of Applied Physics, Russian Academy of Sciences, Nizhny Novgorod 603950, Russia}

\date{\today}

\begin{abstract}
We determine how accurately the amplitude of a counterdiabatic pulse must be set to suppress excitation in a Landau--Zener sweep. For a known gap and a fixed pulse shape, the ideal amplitude cancels transitions throughout the sweep. Equal deviations above and below this amplitude give the same final excitation probability at every sweep rate. A hundredfold reduction relative to the sweep without the pulse allows an amplitude error of $9.55\%$ in the slow limit and $6.38\%$ in the fast limit. The tolerance is wider in a slow sweep because transition amplitudes accumulated at different times partly cancel. We obtain the curvature of the final excited population at the ideal amplitude from a single integral. The resulting tolerance estimate has relative error $O(r)$ as the target fraction $r$ of the bare excitation tends to zero, uniformly in the dimensionless sweep rate $\delta$. For $r=0.01$ the relative error is below $0.2\%$ at the sampled sweep rates. At $\delta=2$ the estimate gives $8.288\%$, compared with $8.299\%$ from direct propagation. For slow sweeps we also derive the prefactor of the exponentially small excitation probability and its first correction, of order $\delta^{2/3}$, with an $O(\delta)$ relative remainder uniform as the ideal amplitude is approached.
\end{abstract}

\maketitle

\section{Introduction}
A two-level system prepared in its ground state can emerge excited after a sweep through an avoided crossing. Slowing a linear sweep suppresses that probability exponentially in the inverse sweep rate~\cite{zener1932}. An auxiliary field offers a second way to control the final population. At its prescribed strength it rotates the state with the instantaneous eigenbasis and cancels transitions throughout the passage \cite{berry2009,guery2019}. Experiments with Bose--Einstein condensates in optical lattices have compared Landau--Zener sweeps and transitionless protocols under variations of control parameters~\cite{malossi2013}. For a pulse of the prescribed shape, the gain $\eta$ is its amplitude divided by the ideal amplitude. We consider $0\leq\eta\leq2$, from the bare sweep with the pulse off to twice the ideal amplitude. At each sweep rate we determine the interval around $\eta=1$ in which the final excitation probability is at most a prescribed fraction of its value in the bare sweep. The excitation is symmetric about $\eta=1$, so the half-width of this interval gives the tolerance for either sign of the gain error.

The curvature of the final excited population at the ideal gain measures sensitivity to a small systematic error~\cite{ruschhaupt2012}. For gains below unity, Cardoso found that the excitation probability decreases exponentially with inverse sweep rate and vanishes quadratically as the gain approaches unity~\cite{cardoso2024}. Theologou, Andersen, and Wimberger varied the gain of the same Lorentzian pulse and computed the mean excitation over a distribution of gaps~\cite[Sec.~5.2, Table~1 and Fig.~8]{randomgap2026}. Here the gap is fixed, so that the dependence of the population on gain can be compared directly with the target for that crossing.

The two limiting regimes give different tolerances for the same population target. In a slow sweep the gain error changes the prefactor of an exponentially small probability, whereas in a fast sweep the residual pulse area determines the rotation of the state. At any sweep rate we calculate the population curvature at the ideal gain and use it to predict the tolerance for a small target fraction. We test the prediction by propagating the two-level system at the predicted gain. Our slow-sweep result revises the prefactor in Cardoso's expression~\cite{cardoso2024} and gives the first finite-rate correction.

\section{Two-level Hamiltonian and counterdiabatic field}
\label{sec:model}
We consider the Landau--Zener model with uncoupled energies $+vt$ and $-vt$ ($v>0$) and a constant coupling $\Delta>0$. In the fixed (diabatic) basis the spinor $\psi_0$ for the bare sweep obeys
\[
 \ii\hbar\frac{\dd\psi_0}{\dd t}=H_0(t)\psi_0,\qquad
 H_0(t)=\Delta\sigma_x+vt\sigma_z ,
\]
where the $\sigma_j$ are Pauli matrices. The minimum gap is $2\Delta$ at $t=0$.

We measure time in units of the crossing time $\Delta/v$ and energy in units of $\Delta$. The dimensionless time and sweep rate are
\[
 \tau=\frac{vt}{\Delta},\qquad
 \delta=\frac{\hbar/\Delta}{\Delta/v}=\frac{\hbar v}{\Delta^2}.
\]
At fixed gap a larger $\delta$ means a faster sweep. The bare equation now reads 
\[
\ii\delta\,\frac{\dd\psi_0}{\dd\tau}=(\sigma_x+\tau\sigma_z)\psi_0.
\]

The instantaneous energies of $H_0$ are $\pm\Delta E(\tau)$, where $E(\tau)=\sqrt{1+\tau^2}$. The upper and lower eigenstates are, respectively, the first and second columns of
\[
 \cU(\tau)=e^{-\ii\theta\sigma_y/2}
 =\begin{pmatrix}
    \cos(\theta/2)&-\sin(\theta/2)\\
    \sin(\theta/2)& \cos(\theta/2)
  \end{pmatrix},
\]
with $\cot\theta=\tau$ and $0<\theta<\pi$. As $\theta$ decreases from $\pi$ to zero, the second column of $\cU$ changes from $(-1,0)^T$ to $(0,1)^T$. The initial minus sign is an overall phase, so a system that follows the lower eigenstate throughout the sweep undergoes complete population transfer from the first diabatic state to the second.

We write $\psi_0=\cU b_0$, where $b_0=(b_{0,+},b_{0,-})^T$ contains the amplitudes of the upper and lower instantaneous eigenstates of $H_0$, respectively. Substituting this expression for $\psi_0$ into the dimensionless equation for the bare sweep gives
\[
 \begin{aligned}
 \ii\delta\,\frac{\dd b_0}{\dd\tau}
 &=\left[E(\tau)\sigma_z-\ii\delta\,\cU^\dagger
                   \frac{\dd \cU}{\dd\tau}\right]b_0\\
 &=\left[E(\tau)\sigma_z-\frac{\delta}{2}
                   \frac{\dd\theta}{\dd\tau}\,\sigma_y\right]b_0 .
 \end{aligned}
\]
The diagonal term defines the phase for each level. The off-diagonal term couples two levels because their eigenstates change with time.

Since $\cU^\dagger\sigma_y \cU=\sigma_y$, a term proportional to $\sigma_y$ has the same matrix in both bases. We can therefore cancel the off-diagonal coupling throughout the sweep by adding the counterdiabatic term~\cite{berry2009}:
\begin{equation*}
%\label{cd-term}
 \frac{H_{\rm cd}(t)}{\Delta}=\frac{\delta}{2}\frac{\dd\theta}{\dd\tau}\sigma_y
 =-\frac{\delta}{2(1+\tau^2)}\,\sigma_y.
\end{equation*}
In physical units $H_{\rm cd}(t)=(\hbar/2)(\dd\theta/\dd t)\sigma_y$. The coefficient of $\sigma_y$ has a Lorentzian profile centered at $t=0$ with half-width $\Delta/v$. Under $H_0+H_{\rm cd}$ a system prepared in the lower level of $H_0$ follows it at any sweep rate.

At each sweep rate we vary the pulse amplitude by multiplying $H_{\rm cd}$ by a constant gain $\eta$, keeping the width and center fixed. The total Hamiltonian $H_0+\eta H_{\rm cd}$ gives the fixed-basis equation for the driven spinor $\psi$~\cite[Eq.~(37)]{cardoso2024},
\begin{equation}
 \ii\delta\,\frac{\dd\psi}{\dd\tau}
 =\left[\sigma_x+\tau\sigma_z
        -\frac{\eta\delta}{2(1+\tau^2)}\sigma_y\right]\psi.
 \label{eq:model}
\end{equation}

For the driven sweep the instantaneous amplitudes are $b=\cU^\dagger\psi$. In this basis, adding $\eta H_{\rm cd}/\Delta$ to the coupling and writing the signed gain error as $\eps=1-\eta$, Eq.~\eqref{eq:model} becomes
\begin{equation}
 \ii\delta\,\frac{\dd b}{\dd\tau}=
 \left[\sqrt{1+\tau^2}\,\sigma_z+
       \frac{\eps\delta}{2(1+\tau^2)}\,\sigma_y\right]b.
 \label{eq:basis}
\end{equation}
We prepare the system in the lower eigenstate of $H_0$. In our phase convention, this eigenstate approaches $(-1,0)^T$ as $\tau\to-\infty$, while the upper eigenstate approaches $(1,0)^T$ as $\tau\to+\infty$. These spinors differ only by an overall sign and represent the same diabatic state. Since the pulse vanishes at both ends of the sweep, the final excitation probability $P_\eta=|b_+(+\infty)|^2$ is also the probability of finding the system in its initially occupied diabatic state for any gain $\eta$.

With the pulse off ($\eta=0$), the excitation probability is exactly $P_0=\PLZ=\exp(-\pi/\delta)$~\cite{zener1932}. At perfect calibration ($\eta=1$), Eq.~\eqref{eq:basis} is diagonal and $P_1=0$. The off-diagonal coupling in Eq.~\eqref{eq:basis} is proportional to $\eps$. Since it connects opposite levels, only odd powers of this coupling contribute to the transition amplitude from the lower level to the upper one. The excitation amplitude is therefore odd in $\eps$, so $P_{1+\eps}=P_{1-\eps}$ at every sweep rate.

\section{Excitation and gain tolerance}
\subsection{Fast- and slow-sweep limits}
\label{sec:limits}

We compare the two limits in terms of the surviving fraction
$R=P_\eta/\PLZ$, with both probabilities evaluated at the same
sweep rate. The relative dynamical phase accumulated by the two
instantaneous states of $H_0$ from the crossing to time $\tau$ is
$s(\tau)/\delta$, where
\[
 s(\tau)=2\int_0^\tau\sqrt{1+u^2}\,\dd u .
\]
We remove the dynamical phases by writing
$b_\pm=e^{\mp\ii s/(2\delta)}c_\pm$. For the upper level,
Eq.~\eqref{eq:basis} then gives
\[
 \frac{\dd c_+}{\dd\tau}
 =-\frac{\eps}{2(1+\tau^2)}\,e^{\ii s(\tau)/\delta}c_- .
\]
For a system initially in the lower level, $c_+(-\infty)=0$.
We choose the overall phase so that $c_-(-\infty)=1$, as in
Appendix~\ref{app:physical} [Eq.~\eqref{eq:interaction}].

\begin{figure*}[t]
\centering
\includegraphics[width=.97\textwidth]{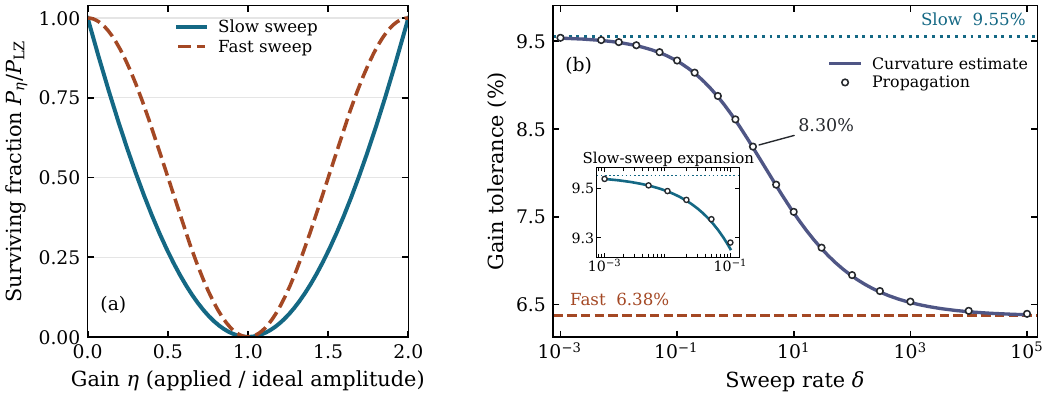}
\caption{(a) Surviving fraction $R=P_\eta/\PLZ$ versus gain in the fast
and slow limits [Eqs.~\eqref{eq:fast} and~\eqref{eq:leading}]. Both curves
are symmetric about the ideal gain $\eta=1$, as required by the exact
symmetry at every sweep rate (Sec.~\ref{sec:model}). (b) Gain tolerance for a
hundredfold reduction of excitation. The horizontal lines mark the
limiting tolerances of $9.55\%$ for slow sweeps and $6.38\%$ for fast
sweeps, a reduction of about one third. Open circles give the thresholds from two-level propagation
and the solid curve gives the curvature estimate, Eq.~\eqref{eq:curvatureSetting}.
The marked point at
$\delta=2$ is discussed in Sec.~\ref{sec:curvature}. The inset compares
the slow-sweep expansion of Eq.~\eqref{eq:inverse} with propagation
through $\delta=0.1$.}
\label{fig:calibration}
\end{figure*}

In a fast sweep, the relative phase changes little over the
central part of the pulse. As $\delta\to\infty$, the phase factor
tends to unity at each fixed $\tau$. Since the far tails contain
arbitrarily little pulse area, we can set the phase factor to unity
in calculating the limiting evolution (Appendix~\ref{app:pulse-area}).
The residual coupling then rotates the Bloch vector about the $y$ axis
through the angle
$\phi_{\rm res}=\eps\int_{-\infty}^{\infty}\dd\tau/(1+\tau^2)=\pi\eps$.
Acting on the initial spinor $(0,1)^T$, the rotation
$e^{-\ii\phi_{\rm res}\sigma_y/2}$ gives the excitation amplitude
$c_+(+\infty)=-\sin(\phi_{\rm res}/2)$. Since $\PLZ\to1$, we obtain
\begin{equation}
 \lim_{\delta\to\infty} R=\sin^2\!\left(\frac{\pi\eps}{2}\right).
 \label{eq:fast}
\end{equation}
The impulsive solution of Theologou \textit{et al.} gives the same
diabatic survival probability, $\cos^2|\mathbf n|=\sin^2(\pi\eps/2)$,
for an applied pulse of spinor area $|\mathbf n|=\pi\eta/2$ in the
limit $a=1/\sqrt\delta\to0$~\cite[Eq.~(B.21)]{randomgap2026}.

In a slow sweep, the relative phase varies rapidly during the pulse,
so contributions to the excitation amplitude from different times
largely cancel. The exponential suppression is governed by the
zero of the bare level spacing at $\tau=\ii$ in the upper half
of the complex time plane. Its position in the phase coordinate,
$s(\ii)=\ii\pi/2$, gives the factor $e^{-\pi/(2\delta)}$ in the
amplitude and hence $\PLZ$ in the probability.
To determine the prefactor, we first relate the incoming and outgoing
waves to the normalized states of the two-level system
(Appendix~\hyperref[eq:scalar]{\ref*{app:derivation}\,1}). We then separate
the exponential factor and match the solutions near the gap zero to these waves
(Appendix~\ref{app:lz-factor}--\ref{app:local-matching}).
At fixed gain, we find
\begin{equation}
 \lim_{\delta\to0} R=4\sin^2\!\left(\frac{\pi\eps}{6}\right).
 \label{eq:leading}
\end{equation}
The same sine dependence occurs in earlier treatments of slow
two-level transitions~\cite{berrylim1993,betz_teufel}.

Keeping the next term in the same matching calculation gives the
first correction to Eq.~\eqref{eq:leading} at small but finite $\delta$,
\begin{equation}
 R=4\sin^2\!\left(\frac{\pi\eps}{6}\right)
   \left[1+g(|\eps|)\delta^{2/3}+O(\delta)\right].
 \label{eq:law}
\end{equation}
For $0<x=|\eps|<1$, the coefficient can be expressed in terms of
$x_\pm=(1\pm x)/6$ as
\[
g(x)=\frac{6^{2/3}\pi^2\Gamma(1/3)\,x}
{10\,\Gamma(2/3)^2\sin(\pi x/6)\Gamma(x_-)\Gamma(x_+)} .
\]
This function is positive and decreases from $g(0)=0.2934828\ldots$
through $g(1/2)\simeq0.2206$ to $g(1)=0$
(Sec.~1.4 of the Supplemental Material~\cite{supplemental}).
Thus at intermediate gain errors a finite sweep rate raises $R$ above
its slow-limit value for sufficiently small $\delta$.
The $O(\delta)$ remainder in brackets is bounded uniformly for
$|\eps|\leq1$, so the two-term formula retains its relative accuracy
as the gain approaches unity. At $\eps=0$ the bracket is defined by
continuous extension and the population is exactly zero.
Section~\ref{sec:weak-check} tests both terms independently in the
limit of a weak applied pulse.

Figure~\ref{fig:calibration}(a) compares the two limiting curves.
At half the ideal gain, the pulse leaves $26.8\%$ of the bare
excitation in the slow limit and $50\%$ in the fast limit.
The curves meet at perfect calibration and at $|\eps|=1$.
For $0<|\eps|<1$, the surviving fraction is larger in the fast
limit. Thus, for the same relative suppression of excitation,
the gain tolerance is smaller in the fast limit.

\subsection{Setting the gain for a target population}
At a fixed sweep rate, the target is $P_\eta\leq r\PLZ$, or equivalently
$R\leq r$, with $0<r<1$. Starting at the ideal gain, we increase
$|\eps|$ until $R=r$ for the first time. This value, $\eps_r(\delta)$,
is the gain tolerance. All smaller values of $|\eps|$ meet the target, and
the two threshold gains are $\eta=1\pm\eps_r$.

Solving $R=r$ in the two limits [Eqs.~\eqref{eq:fast}
and~\eqref{eq:leading}] gives the tolerances
\begin{equation}
 \eps_{\rm slow}(r)=\frac{6}{\pi}\arcsin\!\left(\frac{\sqrt r}{2}\right),
 \qquad \eps_{\rm fast}(r)=\frac{2}{\pi}\arcsin\sqrt r .
 \label{eq:limiting-tolerances}
\end{equation}
For a hundredfold reduction ($r=0.01$), the allowed gain errors are
$9.55\%$ and $6.38\%$, respectively [Fig.~\ref{fig:calibration}(b)].
For $r\ll1$ the two tolerances approach $3\sqrt r/\pi$ and
$2\sqrt r/\pi$ to leading order, so their ratio $\eps_{\rm fast}/\eps_{\rm slow}$
tends to $2/3$.

At fixed $r$ and small but finite $\delta$, setting $|\eps|=\eps_{\rm slow}$
leaves $R$ above the target because $g(\eps_{\rm slow})>0$ in Eq.~\eqref{eq:law}.
The gain error must therefore be reduced. To first order in
$\delta^{2/3}$, the required reduction is the excess
$r\,g(\eps_{\rm slow})\delta^{2/3}$ divided by the slope
$(2\pi/3)\sin(\pi\eps_{\rm slow}/3)$ of the slow-limit curve. This gives
\begin{equation}
 \eps_r(\delta)=\eps_{\rm slow}-\frac{3}{\pi}
 \tan\!\left(\frac{\pi\eps_{\rm slow}}{6}\right)
 g(\eps_{\rm slow})\,\delta^{2/3}+O(\delta).
 \label{eq:inverse}
\end{equation}
For small target fractions, we can also determine the tolerance away
from either limit by calculating the response near the ideal gain.

\subsection{Predicting the tolerance from the population curvature}
\label{sec:curvature}
At fixed sweep rate $\delta$, the excitation amplitude is odd in the
gain error, so the final population near perfect calibration has the
expansion
\[
 P_{1-\eps}(\delta)=\chi(\delta)\eps^2+O(\eps^4).
\]
We call $\chi$ the population curvature. It is half the second
derivative of $P_\eta$ with respect to gain at $\eta=1$, the standard
sensitivity measure for a systematic control error~\cite[Sec.~5]{ruschhaupt2012}.
Equating the quadratic term to the target population $r\PLZ$ gives an
estimate of the first-crossing tolerance,
\begin{equation}
 \widehat{\eps}_r(\delta)=\sqrt{\frac{r\,\PLZ(\delta)}{\chi(\delta)}} .
 \label{eq:curvatureSetting}
\end{equation}

To calculate $\chi$, we use the fact that at perfect calibration the
state remains in the lower level. To first order in $\eps$, an interval
$\dd\tau$ contributes $\tfrac12\eps\,e^{\ii s/\delta}\dd\theta$ to the
upper-level amplitude. Integration gives
$c_+(+\infty)=-\eps\mathcal J_\delta+O(\eps^3)$
[Appendix~\ref{app:physical}, Eq.~\eqref{eq:J}]. Hence
\begin{equation}
 \chi=|\mathcal J_\delta|^2,\quad
 \mathcal J_\delta=\frac12\int_{-\infty}^{\infty}
  \frac{e^{\ii s(\tau)/\delta}}{1+\tau^2}\,\dd\tau .
 \label{eq:fourier}
\end{equation}
For slow sweeps, contributions from different times nearly cancel
in Eq.~\eqref{eq:fourier}. For numerical work we therefore use the
equivalent integral for $\sqrt{\chi/\PLZ}$ in Sec.~4.2 of the
Supplemental Material~\cite{supplemental}, in which the exponential
suppression has already been factored out.

At $\delta=2$ the bare sweep excites $20.8\%$ of the population, so a
hundredfold reduction calls for an excited population of $0.208\%$.
Quadrature gives $\chi/\PLZ=1.45564$. Substitution in
Eq.~\eqref{eq:curvatureSetting} gives a tolerance of $8.288\%$,
compared with $8.299\%$ from propagation. The two threshold gains are
approximately $0.917$ and $1.083$.
At the slow-limit tolerance the population exceeds the target by
$32.4\%$, whereas at the curvature estimate it falls short by $0.25\%$.
The latter setting thus reduces the population error by a factor of
about 130.

Since $\chi/\PLZ=\lim_{\eps\to0}R/\eps^2$, the uniform remainder
in Eq.~\eqref{eq:law} allows us to take this limit in the slow-sweep
expansion. For fast sweeps the phase factor in Eq.~\eqref{eq:fourier}
tends to unity at each fixed $\tau$. The Lorentzian is integrable,
so $\mathcal J_\delta\to\pi/2$. In this limit $\PLZ\to1$ as well.
The two limits are
\begin{align}
\frac{\chi(\delta)}{\PLZ}
&=\frac{\pi^2}{9}\big[1+g(0)\delta^{2/3}
+O(\delta)\big] \quad (\delta\to0),
\nonumber\\
\lim_{\delta\to\infty}\frac{\chi(\delta)}{\PLZ}&=\frac{\pi^2}{4}.
\label{eq:chiLimits}
\end{align}
Appendix~\ref{app:local-matching} gives an independent calculation of
$g(0)$ directly from Eq.~\eqref{eq:fourier}. The fast limit gives the
sensitivity of a resonant $\pi$ pulse to a systematic gain
error~\cite[Sec.~5.1]{ruschhaupt2012}.

In the slow limit we can compare the curvature approximation
with the simple scaling $R=\eps^2$ over the full gain interval.
Since $\sin x/x$ decreases on $0<x\leq\pi/6$, Eq.~\eqref{eq:leading}
gives
\[
 \eps^2\leq R_{\rm slow}(\eps)=4\sin^2(\pi\eps/6)
       \leq (\pi^2/9)\eps^2,\qquad |\eps|\leq1 .
\]
The relative excess $R_{\rm slow}/\eps^2-1$ increases from zero
at $|\eps|=1$ to $\pi^2/9-1\simeq9.66\%$ as $|\eps|\to0$.
The quadratic approximation based on the curvature gives the upper
bound.

With the limiting curvatures in Eq.~\eqref{eq:chiLimits}, the estimate
in Eq.~\eqref{eq:curvatureSetting} reproduces the leading small-$r$
values of the two exact tolerances in Eq.~\eqref{eq:limiting-tolerances}.
At every finite sweep rate the normalized response satisfies
\[
\frac{\pi}{3}< \sqrt{\frac{\chi(\delta)}{\PLZ(\delta)}}
<\frac{\pi}{2}\qquad(0<\delta<\infty).
\]
The normalized response approaches $\pi/3$ in the slow limit and
$\pi/2$ in the fast limit. The lower bound keeps $\chi/\PLZ$ away
from zero even when the bare excitation is exponentially small. Together
with a uniform bound on the higher orders in the transition amplitude,
it gives
\begin{equation}
\label{eq:tolerance-error}
\eps_r(\delta)=\widehat{\eps}_r(\delta)[1+O(r)]\qquad(r\to0)
\end{equation}
with one error constant for all $\delta>0$. Section~1.6 of the Supplemental
Material~\cite{supplemental} proves the response bounds and this relative
error estimate for the first crossing. In
Eq.~\eqref{eq:law} the sweep rate tends to zero and the bound holds
for all $|\eps|\leq1$.

At the 18 sampled sweep rates the curvature estimate underestimates
the gain tolerance for $r=0.01$ by $0.043$--$0.167\%$
(Table~S1~\cite{supplemental}). For the less stringent target $r=0.1$,
its relative underestimate is $0.42\%$ in the slow limit and $1.72\%$
in the fast limit. These last two values follow by comparing
Eq.~\eqref{eq:curvatureSetting} with the exact limiting tolerances in
Eq.~\eqref{eq:limiting-tolerances}.

\section{Tests of the excitation and gain-tolerance formulas}

We test two predictions against direct evolution of the two-level
system. The first is the surviving fraction $R$ at a prescribed gain,
and the second is the gain
error that reduces $R$ to a prescribed target. For slow sweeps
$\PLZ$ can be too small to represent in double precision. We therefore
factor out the bare exponential and calculate $R$ on complex-time
contours. One calculation integrates the fixed-basis spinor in
Eq.~\eqref{eq:model}, the other the instantaneous amplitudes in
Eq.~\eqref{eq:basis}, with different contours and boundary data. For
the 91 sampled pairs of sweep rate ($0.001$ to $0.5$) and gain error
($0.001$ to $1$), the largest relative difference between the two
values of $R$ is $4.03\times10^{-10}$.

\begin{figure}[tbp]
\includegraphics[width=.95\columnwidth]{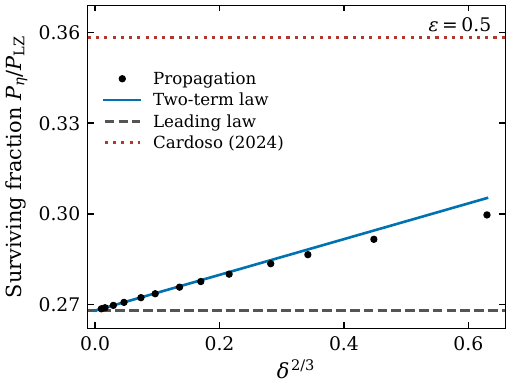}
\caption{Surviving fraction at half the ideal gain. The lower horizontal
line gives the slow limit from Eq.~\eqref{eq:leading}, and the upper
one gives Cardoso's prediction~\cite{cardoso2024}. At small $\delta$
the calculated points approach the lower line with the slope in
$\delta^{2/3}$ predicted by Eq.~\eqref{eq:law}.}
\label{fig:rates}
\end{figure}

At fixed gain, Eq.~\eqref{eq:law} predicts both the intercept and the
initial slope of $R$ plotted against $\delta^{2/3}$. The intercept is
the slow-limit surviving fraction from Eq.~\eqref{eq:leading}, and
the slope is that fraction times $g(|\eps|)$. Figure~\ref{fig:rates}
compares these predictions with propagation at half the ideal gain.
At $\delta=0.01$ the finite-rate correction reduces the relative error
in $R$ from $1.00\%$ to $0.0117\%$ (Table~\ref{tab:half}). Over the
sampled partially driven points with $\delta\leq0.01$, the largest
relative errors of the leading and two-term predictions are $1.33\%$
and $0.0137\%$, respectively.

Near perfect calibration the quantity to compare with the curvature
integral is $R/\eps^2$. In a separate calculation at $\delta=0.01$
and $\eps=0.1$, propagation gives $R/\eps^2=1.11025$, close to the
small-error limit $\chi/\PLZ=1.11141$ from Eq.~\eqref{eq:fourier}.

To test the gain tolerance we fix $r=0.01$ and vary the gain at each
of 18 sweep rates from $\delta=0.001$ to $10^5$. Starting at perfect
calibration, we search outward in $|\eps|$ and locate the root of
$R=0.01$ in the first sampled interval that brackets the target.
At each resulting gain the independent propagator gives
$|R-0.01|\leq1.03\times10^{-13}$. Comparing these gain settings
with Eq.~\eqref{eq:curvatureSetting} tests the curvature estimate, which underestimates the tolerance by $0.043$--$0.167\%$ on the sampled
sweep rates [Fig.~\ref{fig:calibration}(b)]. At $\delta=2$ we also
verify that the root is the first crossing and check the population
by real-time propagation, both at the root and at the slow-limit gain
setting. Section~4 of the Supplemental Material~\cite{supplemental}
gives the numerical procedures and the individual thresholds (Table~S1).

\begin{table}[htbp]
\caption{Surviving fraction $R=P_\eta/\PLZ$ from direct propagation
at gain $\eta=1/2$. The last two columns give the absolute relative
errors of the leading and two-term predictions.}
\label{tab:half}
\begin{ruledtabular}
\begin{tabular}{rccc}
$\delta$ & $R$ & Leading error (\%) & Two-term error (\%)\\
\hline
$0.1$   & $0.2800005066$ & $4.30403$  & $0.244386$\\
$0.01$  & $0.2706611911$ & $1.00199$  & $0.0117498$\\
$0.001$ & $0.2685388534$ & $0.219581$ & $0.000548535$\\
\end{tabular}
\end{ruledtabular}
\end{table}

At the fast end of Fig.~\ref{fig:calibration}(b), two effects can be
resolved. The pulse tails give a finite-rate correction
$\sqrt{2/(\pi\delta)}$ to the limiting curvature estimate
[Eq.~\eqref{eq:fastcurvature}]. At $\delta=10^5$ the corrected estimate
agrees with the curvature integral to about $10^{-5}$ in relative terms.
Even in the fast limit, the finite target fraction leaves a difference. At $r=0.01$ the quadratic estimate $2\sqrt r/\pi$ lies $0.17\%$ below
the exact tolerance $\eps_{\rm fast}$ in Eq.~\eqref{eq:limiting-tolerances}.

\subsection{Comparison with Cardoso's slow-sweep formula}
For the same incoming and outgoing levels, Cardoso obtained
$\cos^2(\pi\eta/2)e^{-2\eta/3}$ for the limiting surviving fraction~\cite[Eq.~(47)]{cardoso2024}. 
The two expressions agree at $\eta=0$ and
$\eta=1$, where the excitation equals the bare one or vanishes, and
differ in between. At $\eta=1/2$ the earlier formula gives $0.35827$
against $4\sin^2(\pi/12)=0.26795$ from Eq.~\eqref{eq:leading}, about
$33.7\%$ larger. Both values refer to $\delta\to0$ at fixed gain.
The discrepancy is in the prefactor of the same Landau--Zener
exponential.
Equation~\eqref{eq:leading} follows from the channel normalization and
the Bessel connection of Appendix~\ref{app:derivation}.

The exact gain symmetry provides a further check. Continuing the
published expression to gains above unity gives
$\sin^2(\pi\eps/2)\,e^{-2/3}e^{2\eps/3}$, which assigns different
probabilities to opposite gain errors.

Two steps in the derivation affect the prefactor. The residue
exponential~\cite[Eq.~(42)]{cardoso2024} fixes the eigenvalues of the
evolution matrix for a loop around the pole at $\tau=\ii$ (the monodromy).
To obtain its matrix elements between the physical states, the local
solutions must also be continued to the point where those states are
specified. For example, at $\eta=1$ the exact monodromy at $\tau=0$ is
\[
\sigma_z\sinh\frac{\pi}{2\delta}+\ii\sigma_y\cosh\frac{\pi}{2\delta}
\;\ne\;\ii\sigma_y .
\]

In Appendix~A of Ref.~\cite{cardoso2024}, the dynamical contribution to the probability is $\exp[-2D(\alpha)/\delta]$. Here
$\alpha=\eta\delta/2$, and $D(\alpha)$ is the imaginary part of the
integrated instantaneous level spacing of the driven Hamiltonian, from
$\tau=0$ to its upper imaginary turning point. A term linear in
$\alpha$ would give a gain-dependent factor that survives as
$\delta\to0$. Including the contribution from the vicinity of the pole
gives $D'(0^+)=0$, so no such factor arises from this action.
Sections~2 and~3 of the Supplemental Material~\cite{supplemental}
give the monodromy and action calculations, respectively.

Both predictions retain the Landau--Zener exponential and give a
probability quadratic in a small gain error. The pole of the adiabatic
gauge potential and its holonomy are those identified in
Ref.~\cite{cardoso2024}.

In Cardoso's four-state example,
the $1\to2$ channel probability factors into two crossing
probabilities~\cite[Eqs.~(75)--(76)]{cardoso2024}. For a common gain
and small sweep rates $\delta_g,\delta_\gamma$, applying
Eq.~\eqref{eq:leading} to each crossing gives
\[
16\sin^4\!\left(\frac{\pi\eps}{6}\right)
\exp\!\left(-\frac{\pi}{\delta_g}-\frac{\pi}{\delta_\gamma}\right).
\]
Interfering paths would additionally require the relative phases.

\subsection{Consistency check at weak gain}
\label{sec:weak-check}
We can test the first two terms of the slow-sweep law in
Sec.~\ref{sec:limits} by starting from the bare sweep ($\eta=0$) and
turning on a weak pulse. At fixed $\delta$ we write $R=1+\eta S(\delta)+O(\eta^2)$, where
$S(\delta)=(\partial R/\partial\eta)_{\eta=0}$. Thus $S$ measures the initial change in excitation relative to the
bare sweep per unit gain. The linear term arises because the pulse-induced amplitude interferes with
the upper-level amplitude already present in the bare sweep.
Perturbation theory about the exact bare evolution gives $S(\delta)$
at any sweep rate [Appendix~\ref{app:weak-field}, Eq.~\eqref{eq:weak-slope}].
In the slow limit,
\[
 S(\delta)=-\frac{\pi}{\sqrt{3}}
 +\frac{\pi^2}{5\cdot6^{1/3}[\Gamma(2/3)]^2}\,\delta^{2/3}+O(\delta).
\]
The constant term tests the initial gain dependence of the slow-limit
prefactor, and the $\delta^{2/3}$ term tests its first finite-rate
correction. Both agree with the coefficients obtained by expanding the
two explicit terms in Eq.~\eqref{eq:law} about $\eta=0$. In particular,
our limiting slope is $-\pi/\sqrt{3}$, whereas Cardoso's limiting
surviving fraction gives a slope of $-2/3$ at the same gain.

We also compute $S$ directly by propagating the bare spinor together
with its derivative with respect to gain. At the six sweep rates
tested between $0.001$ and $100$, this calculation agrees with the
slope from Eq.~\eqref{eq:weak-slope} to within $10^{-12}$ in absolute
value (Sec.~5.3 of the Supplemental Material~\cite{supplemental}).
For example, at $\delta=1$ the slope is $-1.38265$. A pulse at
$1\%$ of its ideal amplitude gives $R=0.98617$ to first order,
compared with $0.98614$ from propagation at that finite gain.

\section{Discussion}
The allowable gain error depends on how much of the bare excitation
one wishes to suppress. For a hundredfold reduction it is $9.55\%$
in the slow limit and $6.38\%$ in the fast limit. In the slow sweep,
amplitudes generated at different times partly cancel. In the fast
limit the residual rotation accumulates coherently, so the same
population target requires more precise calibration.

An experiment may instead specify an absolute upper-level population
$P_{\rm tar}$. At a given sweep rate the corresponding target fraction
is $r=P_{\rm tar}/\PLZ(\delta)$. If $P_{\rm tar}\geq\PLZ(\delta)$,
the bare sweep already meets the target. For $P_{\rm tar}\ll\PLZ(\delta)$,
the estimated tolerance is $\widehat{\eps}_r=\sqrt{P_{\rm tar}/\chi(\delta)}$,
with relative error of order $P_{\rm tar}/\PLZ(\delta)$ by
Eq.~\eqref{eq:tolerance-error}.

To measure $\chi$ at a fixed sweep rate, one can repeat the
preparation at several small gain errors $\pm\eps$ and plot the final
excited population against $\eps^2$. The slope at the origin is
$\chi$. Its measurement depends on the absolute population since $N$
independent trials give $NP_\eta$ excited outcomes on average. For $|\eps|=0.1$,
propagation gives $P_\eta=2.64\times10^{-16}$ at $\delta=0.1$ and
$3.01\times10^{-3}$ at $\delta=2$. In $10^4$ ideal trials the second
sweep gives about 30 excited outcomes on average, while the expected
number in the first is far below one. The trial count and readout background therefore limit how small
an excitation can be resolved.

Increasing the sweep rate also requires a larger peak coupling.
At fixed gain the pulse area is constant while its half-width
$\Delta/v$ shrinks. The peak coefficient of $\sigma_y$ is therefore
$|H_y|_{\max}=\eta\hbar v/(2\Delta)=\eta\delta\Delta/2$.
For the ideal pulse this peak is $\Delta$ at $\delta=2$ and
$5\times10^4\Delta$ at $\delta=10^5$. If the apparatus can supply
a peak coupling of at most $H_{\max}$, it can realize a prescribed
gain $\eta>0$ only for $\delta\leq2H_{\max}/(\eta\Delta)$.

These results describe coherent passage through a single isolated
crossing with asymptotic preparation and readout. They isolate a
gain error at fixed pulse shape. A different pulse width or shape
changes the times at which the uncompensated rotation acts and is
not covered by this law. Finite endpoints can contribute boundary
transitions, and a spread of gaps requires averaging the populations
at the corresponding gaps~\cite{randomgap2026}. Controls with
restricted operators can also alter the time dependence of the
applied pulse~\cite{sels2017}.

\acknowledgments

This work is supported by the Xi'an Institute of Optics and Precision Mechanics, Chinese Academy of Sciences (XIOPMGZJH086), 
CAS President's International Fellowship Initiative No. 2026PG0002 and 2026PVB0128. 
%Russian Science Foundation Grant No. 26-11-00370 (in part of the developing ...). 
%the Ministry of Science and Higher Education of Russia through the Project No. FZGU-2026-0008 (M.V.F. and A.V.F.).

\section*{Data Availability}
The numerical data and code supporting this article are openly
available on Zenodo~\cite{flegel2026data}.

%\section*{Conflicts of interest}
%The authors declare no conflicts of interest.

\appendix
\section{Excitation amplitude in the instantaneous basis}
\label{app:physical}
At every sweep rate the effective field of $H_0$ rotates through the
same angle $\pi$. To see why the excitation probability nevertheless
depends on the sweep rate, we express the residual coupling on the
real time axis in terms of the relative dynamical phase of the two levels.

\subsection{Removing the phases of the two levels}
Let $E(\tau)=\sqrt{1+\tau^2}$. The level separation in units of $\Delta$
is $2E$. Its time integral is
\begin{equation}
 s(\tau)=\tau E(\tau)+\operatorname{arsinh}\tau,\qquad
 \frac{\dd s}{\dd\tau}=2E(\tau).
 \label{eq:phasecoord}
\end{equation}
The upper and lower instantaneous states acquire dynamical phases
$\mp s/(2\delta)$, respectively. We remove these phases by writing
$b_\pm=\exp[\mp\ii s/(2\delta)]c_\pm$. Substitution in
Eq.~\eqref{eq:basis} gives
\begin{align}
 \frac{\dd c_+}{\dd\tau}&=-\frac{\eps}{2(1+\tau^2)}
                      e^{\ii s/\delta}c_-,\nonumber\\
 \frac{\dd c_-}{\dd\tau}&=\phantom{-}\frac{\eps}{2(1+\tau^2)}
                      e^{-\ii s/\delta}c_+ .
 \label{eq:interaction}
\end{align}
We choose the overall phase of the incoming state so that $c_+(-\infty)=0$ and $c_-(-\infty)=1$. The occupied lower eigenstate approaches $(-1,0)^T$ in the diabatic basis as $\tau\to-\infty$. The final excitation probability is $P_{1-\eps}=|c_+(+\infty)|^2$. Over a time interval $\dd\tau$ the integrated coupling has magnitude $|\eps\,\dd\theta|/2$, while the integrated level separation determines its phase.

\subsection{Curvature at perfect calibration}
At perfect calibration $c_-=1$ throughout the sweep. Substituting
this value in the first line of Eq.~\eqref{eq:interaction} gives the
upper-level amplitude to first order in $\eps$. Each further
application of the off-diagonal coupling changes the level and
supplies another factor of $\eps$. Starting in the lower level, an
odd number of such changes is required to reach the upper one.
Hence $c_+$ is odd and $c_-$ even in $\eps$, giving the population
symmetry of Sec.~\ref{sec:model}.

To justify the small-error expansion on an infinite sweep, observe that
the magnitude of the coupling integrated over the passage is
$\pi|\eps|/2$. The time-ordered term of order $n$ in the evolution is
bounded by $(\pi|\eps|/2)^n/n!$. At each fixed sweep rate this gives
\begin{align}
 c_+(+\infty)&=-\eps \mathcal J_\delta+O(\eps^3),\nonumber\\
 \mathcal J_\delta&=\frac12\int_{-\infty}^{\infty}
              \frac{e^{\ii s(\tau)/\delta}}{1+\tau^2}\,\dd\tau .
 \label{eq:J}
\end{align}
Squaring gives $P_{1-\eps}=\eps^2|\mathcal J_\delta|^2+O(\eps^4)$ and
Eq.~\eqref{eq:fourier}. Since $s$ is odd, pairing the contributions at
$\tau$ and $-\tau$ replaces the exponential in $\mathcal J_\delta$ by its
cosine, so $\mathcal J_\delta$ is real. The small value of the integral for
slow sweeps is then a cancellation between contributions from
different times.

The same integral $\mathcal J_\delta$ occurs in first-order adiabatic
perturbation theory for the bare sweep~\cite[arXiv v2,
Eqs.~(26)--(28)]{degrandi2010}. In that calculation it gives the
approximate slow-sweep prefactor $\pi^2/9$ for a bare transition
whose exact prefactor is one. Here we expand in gain error about
perfect calibration at fixed sweep rate, so $|\mathcal J_\delta|^2$ is the
exact coefficient of $\eps^2$ in the final excited population.

\subsection{Pulse area and the approach to the fast limit}
\label{app:pulse-area}
As $\delta$ increases, $s(\tau)/\delta$ tends to zero on every fixed
time interval. The remote tails can be controlled separately. Outside
$|\tau|\leq T$ the integrated magnitude of the coupling in
Eq.~\eqref{eq:interaction} is
$|\eps|(\pi/2-\arctan T)$. It tends to zero uniformly for
$|\eps|\leq1$. Unitarity bounds the change in the evolution by the integral of the
discarded generator, so the limiting evolution follows by setting the
phase factors to one over the full passage.

In this limit the residual Hamiltonian is proportional to $\sigma_y$
at every time. Since the generators commute, the evolution with the
free phases removed is
\begin{equation*}
 U_{\rm fast}
   =\exp\!\left[-\frac{\ii\eps\sigma_y}{2}
       \int_{-\infty}^{\infty}\frac{\dd\tau}{1+\tau^2}\right]
   =\exp[-\ii\pi\eps\sigma_y/2] .
\end{equation*}
The upper component of $U_{\rm fast}(0,1)^T$ is
$-\sin(\pi\eps/2)$. This proves Eq.~\eqref{eq:fast} and gives
$\chi(\infty)=\pi^2/4$ by small-angle expansion. Convergence of the
evolution is uniform over the stated gain interval. Since the
limiting population increases strictly with $|\eps|$ between zero and
one, the first crossing for any fixed interior target approaches
the fast-limit tolerance $\eps_{\rm fast}$ in Eq.~\eqref{eq:limiting-tolerances}.

To find how quickly the curvature approaches this limit, pair the
two halves of the real-time integral in Eq.~\eqref{eq:J}. The loss
in amplitude relative to a fully coherent rotation is
\[
 \frac{\pi}{2}-\mathcal J_\delta=\int_0^\infty
       \frac{1-\cos[s(\tau)/\delta]}{1+\tau^2}\,\dd\tau .
\]
For positive $\tau$, $s(\tau)=\tau^2+O(\log(2+\tau))$ as
$\tau\to\infty$. Replacing $s$ by $\tau^2$ therefore changes the
integral by at most
$\delta^{-1}\int_0^\infty |s-\tau^2|\,\dd\tau/(1+\tau^2)=O(\delta^{-1})$.
Replacing $1/(1+\tau^2)$ by $1/\tau^2$ gives another $O(\delta^{-1})$ error,
since $1-\cos(\tau^2/\delta)\leq\tau^2/\delta$. With
$y=\tau/\sqrt\delta$, the remaining integral is
$\delta^{-1/2}\int_0^\infty(1-\cos y^2)\,\dd y/y^2$.
Integration by parts gives the Fresnel integral
$2\int_0^\infty\sin(y^2)\,\dd y=\sqrt{\pi/2}$ for its coefficient.
The response $\mathcal J_\delta$ is positive at every sweep rate (Sec.~1.6 of
the Supplemental Material~\cite{supplemental}), so $j_\delta=\mathcal J_\delta/\sqrt{\PLZ}
=\sqrt{\chi/\PLZ}$ and $\widehat{\eps}_r=\sqrt r/j_\delta$. Since
$1/\sqrt{\PLZ}=1+O(\delta^{-1})$, they obey
\begin{align}
 j_\delta&=\frac{\pi}{2}-\sqrt{\frac{\pi}{2\delta}}
               +O(\delta^{-1}),\nonumber\\
 \widehat{\eps}_r&=\frac{2\sqrt r}{\pi}
       \left[1+\sqrt{\frac{2}{\pi\delta}}+O(\delta^{-1})\right].
 \label{eq:fastcurvature}
\end{align}
At $|\tau|\sim\sqrt\delta$ the tails acquire an order-one phase
relative to the pulse center. The Lorentzian pulse area on that time
scale is of order $\delta^{-1/2}$, and the Fresnel integral gives
its weight in the excitation amplitude. At fixed $r$ the exact
fast-limit tolerance is $\eps_{\rm fast}$ in Eq.~\eqref{eq:limiting-tolerances}.

\section{Slow-sweep prefactor and its first correction}
\label{app:derivation}
For a slow sweep, the final excitation has the exponential factor
$\PLZ=e^{-\pi/\delta}$. We calculate its prefactor for
$0\leq\eps\leq1$ and use the symmetry of Eq.~\eqref{eq:basis} for gains
above unity. We eliminate one spinor component to obtain a scalar wave
equation. Near the complex zero of the gap, keeping the leading term
in the local expansion reduces this equation to Bessel form. Matching
its solutions to the incoming and outgoing states gives the slow-sweep
prefactor. The next term in the expansion gives the correction of
order $\delta^{2/3}$ in Eq.~\eqref{eq:law}. We then show how the
matching preserves relative accuracy near perfect calibration. Sections~1.1--1.4 of the Supplemental
Material~\cite{supplemental} give the contour deformation, remainder bounds,
and integral evaluation.

\subsection{Identifying the transition amplitude}
The integrated spacing $s$ of Eq.~\eqref{eq:phasecoord} makes the
relative phase advance at a constant rate. The mixing angle $\theta$ now changes
at rate
\begin{equation*}
 p(s)=\frac{\dd\theta}{\dd s}
      =-\frac{1}{2(1+\tau^2)^{3/2}} .
\end{equation*}
Equation~\eqref{eq:basis} in this coordinate reads
\[\ii\delta \frac{\dd b}{\dd s}=\left(\frac{1}{2}\,\sigma_z-\frac{\eps\delta p}{2}\,\sigma_y\right)b.\]
At either end $p$ tends to zero. The lower-level amplitude then has
phase $e^{\ii s/(2\delta)}$ and the upper one $e^{-\ii s/(2\delta)}$.
Mixing of these two waves determines the final excitation.

Because the residual coupling is proportional to $\sigma_y$, rotating
to its eigenvectors makes that coupling diagonal and $\sigma_z$
off-diagonal, so one component can be eliminated. Write the spinor in
this basis as $(\varphi,\xi)^T$, so that
$b_+=(\varphi+\xi)/\sqrt2$ and
$b_-=\ii(\varphi-\xi)/\sqrt2$, and put $G=\ii\eps p/2$, $U=G^2+\dd G/\dd s$.
The first spinor equation determines $\xi$ algebraically. Substitution
into the second yields
\begin{align}
\xi&=2\ii\delta\left(\frac{\dd\varphi}{\dd s}-G\varphi\right),
\nonumber\\
\frac{\dd^2\varphi}{\dd s^2}&+\left[\frac{1}{4\delta^2}-U(s)\right]\varphi=0 .
\label{eq:scalar}
\end{align}
On the real axis $U=-\eps^2p^2/4+(\ii\eps/2)\dd p/\dd s$ is complex. To
identify the transition probability we therefore recover the
normalization of the physical spinors. The two unit scalar waves give
the endpoint spinors
\[
 e^{\ii k s}\binom{0}{\sqrt2\,\ii},\qquad
 e^{-\ii k s}\binom{\sqrt2}{0},\qquad k=1/(2\delta).
\]
They follow by inserting $\xi=\mp\varphi$ into $b_\pm$ for the two
waves. The initial condition prepares only the first spinor. Denote the
outgoing scalar coefficients of the lower and upper levels by $B_-$
and $B_+$, respectively. The outgoing upper component has squared
modulus $2|B_+|^2$, and the initial spinor has squared norm 2.
In the phase convention of Appendix~\ref{app:physical} we thus have
$c_+(+\infty)=-\ii B_+$ and $P_\eta=|B_+|^2$. Unitarity gives
$|B_-|^2+|B_+|^2=1$. The initial spinor norm fixes the normalization of this
time-evolution problem, so $P_\eta$ carries no transmission denominator.

To isolate $B_+$, continue a unit lower wave in from each end, giving
the scalar solutions $\varphi_L$ and $\varphi_R$. At the right, write $\varphi_L\sim B_- e^{\ii k s}+B_+ e^{-\ii k s}$ and
$\varphi_R\sim e^{\ii k s}$, with the same $k$. The determinant
of the two solutions and their derivatives,
\[
 W_s=\varphi_L\,\partial_s\varphi_R-(\partial_s\varphi_L)\varphi_R,
\]
is called the Wronskian. It is constant because Eq.~\eqref{eq:scalar}
has no first-derivative term. The common outgoing lower wave drops out of this determinant,
leaving $W_s=2\ii kB_+$.

\subsection{Separating the Landau--Zener exponential}
\label{app:lz-factor}
The nearest upper zero of the gap, $\tau=\ii$, lies at
$s_*=s(\ii)=\ii\pi/2$. The real-axis solutions can be continued on a
horizontal line just below this point, on the branch
$-\pi<\arg(s-s_*)<0$ used below. Section~1.1 of the Supplemental
Material~\cite{supplemental} justifies the continuation and the endpoint
normalizations. Measure distance from the zero in phase units by
$z=(s-s_*)/\delta$. We integrate from left to right on
$\Gamma_c=\mathbb R-\ii c$ in the $z$ plane, with $c>0$ fixed and
$\delta$ small enough that $0<c\delta<\pi/2$. On this line
\[
 e^{\ii s/(2\delta)}=e^{-\pi/(4\delta)}e^{\ii z/2}.
\]
To restore the unit coefficient of $e^{\ii z/2}$, we define
the rescaled wave corresponding to a solution $\varphi$ of
Eq.~\eqref{eq:scalar} by
\[
 f(z)=e^{\pi/(4\delta)}\varphi(s_*+\delta z).
\]
Applying this transformation to $\varphi_L$ and $\varphi_R$
gives $f_L$ and $f_R$, respectively. Each tends to $e^{\ii z/2}$
at its own end of $\Gamma_c$. Since the shift by $s_*$
multiplies the two waves by reciprocal factors, at the
right end we have
\[
 f_L(z)\sim B_-e^{\ii z/2}
          +e^{\pi/(2\delta)}B_+e^{-\ii z/2}.
\]
Thus the coefficient of the upper-level wave is
$B_+/\sqrt{\PLZ}$. In the Wronskian $W$ of $f_L$ and $f_R$
with respect to $z$, the two normalization factors give
$e^{\pi/(2\delta)}$, and $\dd/\dd z=\delta\,\dd/\dd s$
supplies a further factor $\delta$. Hence
\begin{equation}
 W=\delta e^{\pi/(2\delta)}W_s=\ii e^{\pi/(2\delta)}B_+,
 \quad P_\eta=\PLZ|W|^2 .
 \label{eq:channels}
\end{equation}
The squared modulus of $W$ is the surviving fraction $R$.

\subsection{The pole and the first correction to the angular coupling}
\label{app:local-matching}
Near $\tau=\ii$ the square-root spacing gives $q=s-s_*\propto
(\tau-\ii)^{3/2}$. To find the fractional powers of the angular coupling,
expand along the imaginary axis, where the coefficients are real.
Put $\rho=1+\tau^2$ and $h_q=\ii q>0$ as $\tau$ approaches $\ii$ from below.
Then
\[
 h_q=\int_0^\rho\sqrt{\frac{y}{1-y}}\,\dd y
   =\frac23\rho^{3/2}\left[1+\frac{3\rho}{10}+O(\rho^2)\right].
\]
Substituting the inverse series into $p=-1/(2\rho^{3/2})$ gives
$p=-1/(3h_q)-a_0 h_q^{-1/3}+O(h_q^{1/3})$. On the branch
$-\pi<\arg q<0$ the same expansion reads
\begin{align}
 p(s)&=\frac{\ii}{3q}-a_0e^{-\ii\pi/6}q^{-1/3}+O(q^{1/3}),
 \nonumber\\
 a_0&=(3/2)^{2/3}/10=0.1310370697\ldots .
 \label{eq:localp}
\end{align}
In $\eps p$ the coefficient of $1/q$ is therefore $\ii\eps/3$.
The next term is smaller by a factor of order $|q|^{2/3}$,
or $\delta^{2/3}$ at fixed $z=q/\delta$.

To calculate the coefficient $g(\eps)$ of the relative
$\delta^{2/3}$ correction in Eq.~\eqref{eq:law}, we first determine
how the $q^{-1/3}$ term in Eq.~\eqref{eq:localp} enters the scalar
wave equation. In terms of $z$ and $f(z)$ introduced in
Appendix~\ref{app:lz-factor}, Eq.~\eqref{eq:scalar} becomes
\begin{equation}
 \frac{\dd^2 f}{\dd z^2}+\left[\frac14-V(z)\right]f=0,
 \quad V(z)=\delta^2 U(s_*+\delta z).
 \label{eq:rescaled}
\end{equation}
Substituting Eq.~\eqref{eq:localp} into $G=\ii\eps p/2$ and using
$U=G^2+\dd G/\dd s$, we obtain at fixed $z$ on $\Gamma_c$
\[
 V(z)=V_0(z)+\delta^{2/3}V_1(z)+O(\eps\delta^{4/3}),
\]
where
\begin{align*}
 V_0(z)&=\frac{\kappa(\kappa+1)}{z^2},\qquad \kappa=\eps/6,\\
 V_1(z)&=\frac{\eps(1+\eps)a_0 e^{\ii\pi/3}}{6z^{4/3}} .
\end{align*}

In the overlap region $1\ll |z|\ll 1/\delta$, we have
$|q|=\delta |z|\ll 1$ and $|V|\ll 1/4$, so we can match
the local solutions to the free waves $e^{\pm\ii z/2}$.
To bound the remainder in the expansion of $W$, we
estimate the error in the potential along the entire
contour $\Gamma_c$ (Appendix~\ref{app:accuracy}).

Keeping only $V_0$ in Eq.~\eqref{eq:rescaled}, we find that
$f(z)/\sqrt z$ satisfies Bessel's equation of order $\nu=1/2+\kappa$
in the variable $z/2$. With $\phi_{\rm H}=\pi\nu/2+\pi/4$,
the normalized solutions are
\begin{align*}
 f_R^{(0)}(z)&=\tfrac12\sqrt{\pi z}\,e^{\ii\phi_{\rm H}}H_\nu^{(1)}(z/2),\\
 f_L^{(0)}(z)&=\tfrac12\sqrt{-\pi z}\,e^{-\ii\phi_{\rm H}}H_\nu^{(2)}(-z/2).
\end{align*}
Each tends to $e^{\ii z/2}$ at its own end of $\Gamma_c$.
For $V=V_0$, continuing $f_L^{(0)}$ above the origin
would give $f_L^{(0)}=f_R^{(0)}$ on the positive real
axis~\cite[Eq.~10.11.5]{DLMF}. The contour $\Gamma_c$
fixed by the real-time evolution in
Appendix~\ref{app:lz-factor} passes below the origin,
so that $\arg(-z)=\arg z+\pi$.
Using the Hankel continuation formula~\cite[Eq.~10.11.4]{DLMF}
\[
 H_\nu^{(2)}(e^{\ii\pi}x)=e^{\ii\pi\nu}H_\nu^{(1)}(x)
             +2\cos(\pi\nu)H_\nu^{(2)}(x)
\]
with $x=z/2$, we find at the right end
\[
 f_L^{(0)}\sim e^{\ii z/2}+2\ii\cos(\pi\nu)e^{-\ii z/2}.
\]
Only the second wave contributes to the Wronskian with $f_R^{(0)}$.
Since $W(e^{-\ii z/2},e^{\ii z/2})=\ii$, we obtain
\[
 A_0=-2\cos(\pi\nu)=2\sin(\pi\eps/6).
\]
Substitution in Eq.~\eqref{eq:channels} gives Eq.~\eqref{eq:leading}.
Sinusoidal leading coefficients are known in superadiabatic
transition theory~\cite{berrylim1993,betz_generic,betz_teufel} and
related scalar reflection problems~\cite{hu_kruskal_I,hu_kruskal_II}.

To find the correction we compare the left solution $f_L^{(0)}$
for $V_0$ with the right solution $f_R$ for the full potential $V$.
Applying Eq.~\eqref{eq:rescaled} to the two solutions gives
\[
 \frac{\dd}{\dd z}W(f_L^{(0)},f_R)=(V-V_0)f_L^{(0)}f_R .
\]
At the left end $f_L^{(0)}$ and $f_L$ have the same normalization,
so this mixed Wronskian tends to the full $W$. At the right end
$f_R$ and $f_R^{(0)}$ agree asymptotically, giving $A_0$. Thus
\[
 W-A_0=-\int_{\Gamma_c}(V-V_0)f_L^{(0)}f_R\,\dd z .
\]
Keeping only the first correction to $V_0$ and using the unperturbed
right solution gives the coefficient of $\delta^{2/3}$ in $W$,
\[
 A_1=-\int_{\Gamma_c}V_1 f_L^{(0)}f_R^{(0)}\,\dd z .
\]
Sections~1.3 and 1.4 of the Supplemental Material~\cite{supplemental}
justify this approximation and evaluate the integral by the
Weber--Schafheitlin formula. The result is
\begin{align}
 A_1&=\frac{K\eps}
 {\Gamma((1-\eps)/6)\,\Gamma((1+\eps)/6)},\nonumber\\
 K&=\frac{\pi^2 6^{2/3}\Gamma(1/3)}{10\Gamma(2/3)^2},
 \qquad g(\eps)=\frac{2A_1}{A_0}.
 \label{eq:g}
\end{align}
Numerically $K\simeq4.76120643$. The factor of two in $g$ comes
from squaring the transition amplitude.
For $0<\eps<1$ both coefficients are positive, fixing the sign of the
finite-rate correction. At $\eps=1$, $g(1)=0$ in agreement with
the exact bare sweep. The fractional scale also follows from
Olver's theory of transition points~\cite{olver1977}.
A $z^{-4/3}$ perturbation occurs in a different scattering
problem~\cite{musiri2003,vcardoso2004}. Here Eq.~\eqref{eq:g}
gives the resulting correction coefficient $g(\eps)$ for the
excitation probability.

We can check $g(0)$ independently from the curvature, without using
the Hankel solutions. Since $p\,\dd s=-\dd\tau/(1+\tau^2)$, shifting
the contour in Eq.~\eqref{eq:J} to $s=s_*+q$ gives
\[
 j_\delta=\frac{\mathcal J_\delta}{\sqrt{\PLZ}}
 =-\frac12\int_{\delta\Gamma_c}p(s_*+q)e^{\ii q/\delta}\,\dd q ,
\]
where $\delta\Gamma_c=\mathbb R-\ii c\delta$. On this line
$\operatorname{Re}(\ii q)>0$ and the first two terms of
Eq.~\eqref{eq:localp} are $-1/(3\ii q)-a_0(\ii q)^{-1/3}$.
With $\ii q$ as the Laplace variable, inversion at $1/\delta$ gives
\[
 \frac{1}{2\pi}\int_{\delta\Gamma_c}
 \frac{e^{\ii q/\delta}}{(\ii q)^\lambda}\,\dd q
 =\frac{\delta^{1-\lambda}}{\Gamma(\lambda)},
 \qquad \lambda=1,\ \tfrac13 .
\]
Both integrals converge conditionally. After subtracting the two
powers along the whole line, the remainder vanishes at both ends.
Its derivative is $O(|q|^{-2/3})$ near zero and $O(|q|^{-4/3})$ at
infinity (Secs.~1.1 and 1.2 of the Supplemental Material~\cite{supplemental}).
Since $|e^{\ii q/\delta}|=e^c$, one integration by parts bounds
its contribution by $O(\delta)$. We find
\[
 j_\delta=\frac{\pi}{3}+
 \frac{\pi a_0}{\Gamma(1/3)}\delta^{2/3}+O(\delta).
\]
Squaring and comparing with Eq.~\eqref{eq:chiLimits} gives
\[
 g(0)=\frac{6a_0}{\Gamma(1/3)}=0.29348281346\ldots ,
\]
in agreement with the continuous limit of Eq.~\eqref{eq:g}.

\subsection{Accuracy close to the ideal gain}
\label{app:accuracy}

Close to the ideal gain the excited population is proportional to $\eps^2$. To
control its relative error, the error in the transition amplitude $W$ must
carry a factor $\eps$. This factor is present in $G$ and in every term
of the potential. On $\Gamma_c$ the first omitted term in the local
expansion of $V$ is bounded by a constant times
$\eps\delta^{4/3}|z|^{-2/3}$. Integrating out to $|z|$ of order
$1/\delta$ gives $O(\eps\delta)$. The outer tails of the full and
comparison potentials have the same integrated bound.

Consequently $\int_{\Gamma_c}|V-V_0|\,|\dd z|=O(\eps\delta^{2/3})$.
The integral equation for the right solution bounds
$|f_R-f_R^{(0)}|$ by a constant times this integral
(Sec.~1.3 of the Supplemental Material~\cite{supplemental}). In the exact
formula for $W-A_0$ in Appendix~\ref{app:local-matching} the difference
of the waves is multiplied by $V-V_0$, so replacing $f_R$ by
$f_R^{(0)}$ costs only $O(\eps^2\delta^{4/3})$. Together these
estimates give
\begin{equation*}
 W=A_0+\delta^{2/3}A_1+O(\eps\delta).
\end{equation*}
The ratio $A_0/\eps$ tends to $\pi/3$ at zero and stays bounded away
from zero on the full interval. Dividing by $A_0$ and using
Eq.~\eqref{eq:channels} therefore gives the uniform relative estimate
in Eq.~\eqref{eq:law}. At zero error the exact cancellation follows
directly from Eq.~\eqref{eq:basis}.

For the inverse formula, the derivative of the slow-limit curve,
$R_{\rm slow}'(\eps)=(2\pi/3)\sin(\pi\eps/3)$, is positive at each
interior tolerance $\eps_{\rm slow}$.
Uniform convergence first confines every threshold crossing for this
target to a neighborhood of $\eps_{\rm slow}$. Expanding there gives
\[
 \eps_r-\eps_{\rm slow}
 =-\frac{r\,g(\eps_{\rm slow})}{R_{\rm slow}'(\eps_{\rm slow})}
   \delta^{2/3}+O(\delta),
\]
which is Eq.~\eqref{eq:inverse}. In particular the expansion applies
to the first crossing used to define the tolerance.

\section{Linear response of the bare sweep}
\label{app:weak-field}
At fixed $\delta>0$ we treat $\eta H_{\rm cd}$ as a perturbation of
the bare Hamiltonian in Eq.~\eqref{eq:model}. The matrix element of
the perturbation requires the incoming and outgoing spinors during
the sweep. We take them from Zener's exact solution in terms of
parabolic cylinder functions~\cite[pp.~699--700]{zener1932}. Malla
\textit{et al.} used the bare solutions to treat a fluctuating
transverse coupling~\cite[Sec.~II]{malla2017}.

With $k=1/(2\delta)$ as in Appendix~\ref{app:derivation}, put
$c_{\rm W}=2\sqrt{k}\,e^{\ii\pi/4}$. In the fixed basis the outgoing
upper solution in our phase convention is
\[
 \psi_{\rm out}(\tau)=\binom{f_1(\tau)}{f_2(\tau)}
 =e^{-\pi k/4}
 \binom{D_{-\ii k}(c_{\rm W}\tau)}
       {(c_{\rm W}/2)D_{-\ii k-1}(c_{\rm W}\tau)} .
\]
Here $D_{-\ii k}$ is a parabolic cylinder function.
The normalization gives $|f_1|\to1$ and $f_2\to0$ as $\tau\to+\infty$.
The incoming state also occupies the first diabatic level, now at
$\tau\to-\infty$. Since $H_0(t)=-\sigma_z H_0(-t)\sigma_z$, the
incoming solution is $\psi_{\rm in}(\tau)=\sigma_z\psi_{\rm out}(-\tau)$.
Their overlap on the real axis is constant. Evaluating it at zero
gives the bare amplitude in this phase convention,
$\mathcal T_{\rm LZ}=|f_1(0)|^2-|f_2(0)|^2=e^{-\pi k}=\sqrt{\PLZ}$.

Let $\mathcal T_\eta$ be the transition amplitude between these
channels, with $\mathcal T_0=\mathcal T_{\rm LZ}$.
Since $s$ is odd, the reflection relating $\psi_{\rm in}$ and
$\psi_{\rm out}$ fixes the same constant phase at both ends after
removal of the dynamical phases. In Sec.~\ref{sec:model} the incoming
lower eigenvector approaches $(-1,0)^T$ and the outgoing upper one
approaches $(1,0)^T$. Hence $\mathcal T_\eta=-c_+(+\infty)$ in the
convention of Appendix~\ref{app:physical}, and $P_\eta=|\mathcal T_\eta|^2$.
First-order perturbation theory gives
\begin{align*}
 \left.\frac{\partial\mathcal T_\eta}{\partial\eta}\right|_0
 &=\frac{\ii}{2}\int_{-\infty}^{\infty}
 \frac{\psi_{\rm out}^\dagger(\tau)\sigma_y\psi_{\rm in}(\tau)}
      {1+\tau^2}\,\dd\tau\\
 &=-\frac12\int_{-\infty}^{\infty}\frac{F(\tau)}{1+\tau^2}\,\dd\tau ,
\end{align*}
where $F(\tau)=f_1(\tau)^*f_2(-\tau)+f_2(\tau)^*f_1(-\tau)$ for real $\tau$.
Here a superscript $*$ denotes complex conjugation. The analytic
continuation of $f_j(\tau)^*$ from the real axis is $[f_j(\tau^*)]^*$
for $j=1,2$.
The continued $F$ is bounded on large upper semicircles
(Sec.~5.1 of the Supplemental Material~\cite{supplemental}).
The pole at $\tau=\ii$ then gives $\partial_\eta\mathcal T_\eta|_0=-\pi F(\ii)/2$,
with $F(\ii)=2\operatorname{Re}[f_1(-\ii)^*f_2(-\ii)]$.
Since $R=|\mathcal T_\eta/\mathcal T_{\rm LZ}|^2$, its initial slope is
$S=-2\pi\operatorname{Re}[f_1(-\ii)^*f_2(-\ii)]/\mathcal T_{\rm LZ}$.
With $z_{\rm W}=-\ii c_{\rm W}=2\sqrt{k}\,e^{-\ii\pi/4}$ this reads
\begin{equation}
 S(\delta)=-2\pi\sqrt{k}\,e^{\pi k/2}
 \operatorname{Re}\!\left[e^{\ii\pi/4}D_{-\ii k}(z_{\rm W})^*D_{-\ii k-1}(z_{\rm W})\right].
 \label{eq:weak-slope}
\end{equation}

In a slow sweep the bare spinor in the residue is evaluated at
$\tau=-\ii$, close to a turning point of the Weber equation. Its
expansion there gives both terms in $S$ quoted in
Sec.~\ref{sec:weak-check}, as worked out in Sec.~5.2 of the Supplemental
Material~\cite{supplemental}. In the fast limit $z_{\rm W}\to0$ and the two orders
approach $0$ and $-1$, respectively. Using $D_0(0)=1$, $D_0'(0)=0$,
$D_{-1}(0)=\sqrt{\pi/2}$, and $D_{-1}'(0)=-1$ gives
\[
 S(\delta)=-\pi\sqrt{\frac{\pi}{2\delta}}+\frac{2\pi}{\delta}
             +O(\delta^{-3/2}) .
\]
The leading term is also obtained for an instantaneous pulse of the
same area. To see the effect of the finite duration, replace
$1/(1+\tau^2)$ in the perturbation integral by $w/(\tau^2+w^2)$.
The dimensionless half-width $w>0$ can now be varied at fixed area,
with $w=1$ for the prescribed pulse. The pole moves to $\ii w$, so
the argument $z_{\rm W}$ in Eq.~\eqref{eq:weak-slope} becomes $wz_{\rm W}$.
The first width-dependent contribution is consequently
$2\pi w/\delta$. At $w=0$ the limiting slope agrees with the
derivative of the normalized impulsive probability in
Ref.~\cite[Eq.~(B.21)]{randomgap2026}, with $a=1/\sqrt{\delta}$,
$|\mathbf n|=\pi\eta/2$, and $\phi=\pi/2$ in its basis.

\end{document}

\maketitle

The excitation probability in Eq.~(5) of the article follows from
the connection coefficient $W$ of Appendix~B. Sections~\ref{sec:contour}--\ref{sec:coefficients}
derive the first two terms of $W$ for slow sweeps. We keep the factor
$\varepsilon$ in the error bound because the amplitude itself vanishes
at the ideal gain. Section~\ref{sec:curvature-uniform} addresses a
different limit. For a small target fraction $r$, it gives the accuracy
of the gain tolerance inferred from the curvature [Eq.~(11) of the
article] at any sweep rate.
Sections~\ref{sec:monodromy} and~\ref{sec:action} examine the
monodromy and the spectral action in Cardoso's calculation.
Section~\ref{sec:numerics} describes the two numerical propagation
methods, compares their results, and gives the gain tolerances.
Section~\ref{sec:weak-field} derives the slow-sweep expansion of the slope
at zero gain and checks the slope against direct propagation.

For the physical probabilities it suffices to take a nonnegative
gain error, $\varepsilon=1-\eta\geq0$. At each sweep rate the symmetry
$P_{1+\varepsilon}=P_{1-\varepsilon}$ gives the same tolerance on
either side of the ideal gain.

\section{Slow-sweep prefactor and gain tolerance}
\label{sec:two-level}
In the phase coordinate $s$ of Appendix~B the nearest zeros of the
bare level spacing lie at $s=\pm\ii\pi/2$. We work just below the
upper zero $s_*=s(\ii)=\ii\pi/2$. Put $q=s-s_*$ and $z=q/\delta$.
We choose the path $\operatorname{Im}s=\pi/2-c\delta$ with fixed $c>0$.
In $z$ it then stays a distance $c$ below the origin. Since
$e^{\ii s/(2\delta)}=e^{-\pi/(4\delta)}e^{\ii z/2}$, we remove the
same exponential factor from both incident waves. The small-$\delta$
estimates below hold uniformly for $0\le\varepsilon\le1$. Their constants may depend on the fixed contour
displacement and the radius of the local expansion. We use $W_s$ for
the Wronskian in $s$ and $W$ for the Wronskian in $z$ of the rescaled
solutions. The norm $\|\cdot\|_1$ is the integral of the absolute value
along the displaced contour of Sec.~\ref{sec:contour}.

\subsection{Deforming the integration path}
\label{sec:contour}
To evaluate the connection coefficient below the upper gap zero, we
continue the scalar potential from the real axis. Its analyticity
allows the contour displacement, while its decay at either end
ensures convergence of the Volterra integrals for the two waves.

In terms of the dimensionless time $\tau$, the phase coordinate
and the derivative of the mixing angle with respect to $s$ are
\begin{equation*}
s=\tau\sqrt{1+\tau^2}+\operatorname{arsinh}\tau,
\qquad p(s)=\frac{\dd\theta}{\dd s}=-\frac{1}{2[1+\tau(s)^2]^{3/2}}.
\end{equation*}
On the real axis $s(\tau)$ is strictly increasing, so $\tau(s)$ and
$p(s)$ are well defined there. To continue this branch into the
complex plane we put $\tau=\sinh u$, which gives
\[
s=\Phi(u)=u+\tfrac12\sinh 2u ,
\]
with $\Phi'(u)=2\cosh^2u$. The only zeros of $\Phi'$ in the closed
strip $|\operatorname{Im}u|\leq\pi/2$ are $u=\pm\ii\pi/2$. They map to
$s=\pm\ii\pi/2$. To follow the inverse in the strip
$\mathcal S=\{s:|\operatorname{Im}s|<\pi/2\}$, note that
\[
\Phi(x\pm\ii\pi/2)=x-\tfrac12\sinh2x\pm\ii\pi/2,
\qquad |\Phi(x+\ii y)|\longrightarrow\infty
\quad (|x|\to\infty)
\]
uniformly for $|y|\leq\pi/2$.

Start with the inverse branch $u(0)=0$. As long as $s$ stays in a
compact subset of $\mathcal S$, these relations prevent $u(s)$ from
reaching the edges of the $u$ strip or escaping to infinity. Since
$\Phi'$ has no zero in the interior, we can continue the inverse along
every path in $\mathcal S$. The strip is simply connected, so the
monodromy theorem gives a single-valued inverse. Thus
$\tau(s)=\sinh u(s)$ and $p(s)$ are analytic throughout $\mathcal S$.

We also need bounds as the path approaches the upper edge away
from $s_*$. At any finite boundary point $s_0\ne\pm\ii\pi/2$, the
possible limits of $u(s)$ are bounded and solve $\Phi(u)=s_0$.
There are only finitely many such roots in the closed strip, all
with $\Phi'(u)\ne0$. Near $s_0$ the inverse stays in one of their
disjoint neighborhoods by continuity and hence extends across the edge.
At infinity
$|s|\asymp e^{2|\operatorname{Re}u|}$ and
$|\cosh u|\asymp e^{|\operatorname{Re}u|}$ uniformly, giving
\begin{equation}
p(s)=O(|s|^{-3/2}),\qquad p'(s)=O(|s|^{-5/2}),
\label{eq:coupling-tails}
\end{equation}
including boundary limits away from $s=\pm\ii\pi/2$. Both powers exceed
$1$, so $|p|^2$ and $|p'|$ are integrable along any horizontal line of
the strip.

The scalar equation (B1) of the article is
$\varphi_{ss}+[k^2-U]\varphi=0$, where $k=1/(2\delta)$,
$U=G^2+\dd G/\dd s$, and $G=\ii\varepsilon p/2$. At either end
$U\to0$. The lower and upper levels then carry the free waves
$e^{\ii ks}$ and $e^{-\ii ks}$, respectively.
We want the upper-wave coefficient generated by an incoming lower
wave, so both auxiliary solutions are normalized to the \emph{lower}
wave at their own end. Let $\varphi_L$ and $\varphi_R$ be
normalized to $e^{\ii ks}$ at the left and right endpoints, respectively.
Variation of constants turns the differential equation into
\begin{align*}
\varphi_L(s)&=e^{\ii ks}+\int_0^\infty\frac{\sin kt}{k}
U(s-t)\varphi_L(s-t)\,\dd t,\\
\varphi_R(s)&=e^{\ii ks}+\int_0^\infty\frac{\sin kt}{k}
U(s+t)\varphi_R(s+t)\,\dd t .
\end{align*}
By Eq.~\eqref{eq:coupling-tails} the potential has a uniform
integrable envelope on every closed substrip of $\mathcal S$. Ordered Volterra iteration therefore
converges locally uniformly and defines holomorphic solutions, whose
values and first derivatives have the required free asymptotics
uniformly on that substrip. Their Wronskian is constant throughout
the strip. We may therefore displace the contour at fixed $\delta$
before taking the slow-sweep limit.

On the rescaled line $\Gamma_c=\mathbb R-\ii c$ with fixed $c>0$,
the potential is $V(z;\delta,\varepsilon)=\delta^2 U(s_*+\delta z)$.
We write $V$ for this full potential and $V_0,V_1$ for the coefficients
of its expansion, suppressing the common gain dependence as in
Appendix~B. The rescaled waves
$f_{L,R}(z)=e^{\pi/(4\delta)}\varphi_{L,R}(s_*+\delta z)$
are normalized to $e^{\ii z/2}$ at their respective ends. Since
$\partial_z=\delta\,\partial_s$, Eq.~(B2) of the article gives
\[
 W=\delta e^{\pi/(2\delta)}W_s,\qquad
 R=\frac{P_{1-\varepsilon}}{\PLZ}=|W|^2,\qquad
 \PLZ=e^{-\pi/\delta}.
\]

\subsection{The local series and its integrated error}
\label{sec:potential}
The first correction to the pole of the angular coupling determines the
scale $\delta^{2/3}$. To bound the resulting error in the transition
amplitude we compare the full and two-term potentials along the entire
contour. Both vanish at perfect calibration, so we retain the gain-error
factor $\varepsilon$ explicitly in the comparison.

Use $\rho=1+\tau^2$ as in Appendix~B.3 of the article. On approaching
$\tau=\ii$ from below along the imaginary axis,
\[
 \ii q=\int_0^\rho\sqrt{\frac{y}{1-y}}\,\dd y
 =\frac23\rho^{3/2}\left[1+\frac{3\rho}{10}+O(\rho^2)\right].
\]
Put $\zeta_p=(3\ii q/2)^{1/3}$, positive on this approach, and
continue with $-\pi<\arg q<0$. Raising the series in brackets to the
power $2/3$ gives
\[
 \zeta_p^2=\rho+\frac{\rho^2}{5}+O(\rho^3),\qquad
 \rho=\zeta_p^2-\frac{\zeta_p^4}{5}+O(\zeta_p^6).
\]
The first series is analytic in $\rho$ with unit derivative at zero.
Its inverse is therefore analytic in $\zeta_p^2$. Substitution gives
\[
 p=-\frac{1}{2\rho^{3/2}}
   =-\frac{1}{2\zeta_p^3}\left[1+\frac{3\zeta_p^2}{10}+O(\zeta_p^4)\right]
   =-\frac{1}{2\zeta_p^3}-\frac{3}{20\zeta_p}+\mathcal E_p(q),
\]
where $\mathcal E_p(q)/\zeta_p$ is analytic in $\zeta_p^2$ near zero. With
$a_0=(3/20)(2/3)^{1/3}=(3/2)^{2/3}/10$ this yields
\begin{equation}
p(s)=\frac{\ii}{3q}-a_0e^{-\ii\pi/6}q^{-1/3}+\mathcal E_p(q),
\quad |\mathcal E_p|\leq C|q|^{1/3},\quad |\mathcal E_p'|\leq C|q|^{-2/3}.
\label{eq:puiseux}
\end{equation}
The derivative bound follows from $\dd\zeta_p/\dd q=\zeta_p/(3q)$
and the analyticity of $\mathcal E_p(q)/\zeta_p$ in $\zeta_p^2$.

To see how the two explicit terms in Eq.~\eqref{eq:puiseux}
enter the potential, write
\[
 G=\frac{\ii\varepsilon p}{2}
   =-\frac{\kappa}{q}-\frac{\varepsilon a_0}{2}e^{\ii\pi/3}q^{-1/3}
      +O(\varepsilon q^{1/3}),\qquad \kappa=\frac{\varepsilon}{6}.
\]
In $U=G^2+\dd G/\dd s$, the cross term in $G^2$ and the derivative of
$q^{-1/3}$ give the respective factors $2\kappa$ and $1/3$ multiplying
$(\varepsilon a_0/2)e^{\ii\pi/3}q^{-4/3}$. Thus $q=\delta z$ gives
\begin{align}
V_0(z)&=\frac{\kappa(\kappa+1)}{z^2},\qquad
V_1(z)=
\frac{\varepsilon(\varepsilon+1)a_0}{6}e^{\ii\pi/3}z^{-4/3},\notag\\
|V-V_0-\delta^{2/3}V_1|
&\leq C\varepsilon\delta^{4/3}|z|^{-2/3}
\quad (|\delta z|<q_{\mathrm{loc}}).
\label{eq:potential-local}
\end{align}
The factor $\varepsilon$ is uniform because
$\varepsilon^2\leq\varepsilon$ on $[0,1]$.

Here $q_{\mathrm{loc}}$ is a fixed radius for the local expansion in $q$.
To integrate the error over the contour, take
$\delta\leq\min\{1,\pi/(4c),q_{\mathrm{loc}}/(2c)\}$ and $z_{\mathrm{loc}}=q_{\mathrm{loc}}/\delta$.
For $|z|<z_{\mathrm{loc}}$, integration of Eq.~\eqref{eq:potential-local} gives a bound
$C\varepsilon\delta^{4/3}z_{\mathrm{loc}}^{1/3}=O(\varepsilon\delta)$.
For $|z|\geq z_{\mathrm{loc}}$, $s=x_s+\ii(\pi/2-c\delta)$ stays away from $s_*$. The boundary
continuation and Eq.~\eqref{eq:coupling-tails} bound the integrals of $|p|^2+|p'|$
uniformly in the height. Since $\dd s=\delta\,\dd z$,
$\int_{|z|\geq z_{\mathrm{loc}}}|V|\,|\dd z|
\leq C\varepsilon\delta$. The inverse-square tail contributes
$O(\varepsilon/z_{\mathrm{loc}})$, and the $z^{-4/3}$ tail contributes
$O(\varepsilon\delta^{2/3}z_{\mathrm{loc}}^{-1/3})$.
With $z_{\mathrm{loc}}=q_{\mathrm{loc}}/\delta$ both are
$O(\varepsilon\delta)$. Consequently
\begin{equation}
\|V-V_0
-\delta^{2/3}V_1\|_1
\leq C\varepsilon\delta,
\qquad \|V_j\|_1\leq C_j\varepsilon\quad(j=0,1).
\label{eq:potential-l1}
\end{equation}
The integrated error thus carries the same factor $\varepsilon$ as
the leading amplitude. This factor is needed when forming a
relative error near perfect calibration.

\subsection{From the potential to the transition amplitude}
\label{sec:variation}
We now use the integrated error in Eq.~\eqref{eq:potential-l1} to
estimate the error in the amplitude. For the rescaled wave equation
(B4) of the article, let $W[V]$ denote the Wronskian of the solutions
normalized at opposite ends of $\Gamma_c$,
\[
 f''+(1/4-V)f=0,\qquad W[V]=W(f_L,f_R)=f_Lf_R'-f_L'f_R,
\]
where primes denote derivatives with respect to $z$. The superscript
$(0)$ denotes a solution for $V_0$ with the same normalization at the
corresponding end of $\Gamma_c$.

Compare the left solution for $V_0$ with the right solution for $V$.
Subtracting their two wave equations after cross multiplication gives
\[
 \frac{\dd}{\dd z}W(f_L^{(0)},f_R)
  =f_L^{(0)}f_R''-(f_L^{(0)})'' f_R
  =(V-V_0)f_L^{(0)}f_R .
\]
At the left end $f_L^{(0)}$ and $f_L$ approach the same free wave
with the same derivative, so the mixed Wronskian tends to $W[V]$.
At the right end $f_R$ and $f_R^{(0)}$ agree asymptotically, giving
$W[V_0]$. Integrating from left to right therefore gives the exact identity
\begin{equation}
 W[V]-W[V_0]=-\int_{\Gamma_c}(V-V_0)f_L^{(0)}f_R\,\dd z .
 \label{eq:wronskian-variation}
\end{equation}
The sign follows from the order of the two endpoint values. No
division by a transmission amplitude enters this relation.

To replace $f_R$ under the integral by $f_R^{(0)}$, we need a bound
on their difference. In the $z$ coordinate the free wave has modulus
$e^{c/2}$ and the Volterra kernel in Sec.~\ref{sec:contour} is
$2\sin(t/2)$ for real $t$. If $\|V\|_1,\|V_0\|_1\leq M_V$, the $n$th
ordered integral for either wave is bounded by
$e^{c/2}(2M_V)^n/n!$. Thus $\|f_{L,R}\|_\infty\leq e^{c/2+2M_V}$,
where the norm is the supremum along $\Gamma_c$, and the same bound
holds for $f_{L,R}^{(0)}$. Subtracting the two right-wave equations,
we use
\[
 V f_R-V_0 f_R^{(0)}
   =(V-V_0) f_R^{(0)}+V(f_R-f_R^{(0)}).
\]
The first term contributes at most $2\|V-V_0\|_1\|f_R^{(0)}\|_\infty$
to the integral. Iterating the second multiplies this bound by at most
$e^{2M_V}$. Hence $\|f_R-f_R^{(0)}\|_\infty\leq C\|V-V_0\|_1$,
where Eq.~\eqref{eq:potential-l1} allows the same $M_V$ and $C$ for all
$0\leq\varepsilon\leq1$ and sufficiently small $\delta$.

In Eq.~\eqref{eq:wronskian-variation} the replacement of $f_R$ by
$f_R^{(0)}$ thus introduces an error $O(\|V-V_0\|_1^2)=O(\varepsilon^2\delta^{4/3})$.
Replacing $V-V_0$ by $\delta^{2/3}V_1$ gives a further error of
$O(\varepsilon\delta)$ by Eq.~\eqref{eq:potential-l1}. Since
$\varepsilon^2\delta^{4/3}\leq\varepsilon\delta$ in this range, we obtain
\begin{equation}
 \begin{aligned}
 W[V]&=A_0(\varepsilon)+\delta^{2/3}A_1(\varepsilon)
              +O(\varepsilon\delta),\\
 A_0&=W[V_0],\qquad
 A_1=-\int_{\Gamma_c}V_1 f_L^{(0)} f_R^{(0)}\,\dd z .
 \end{aligned}
 \label{eq:connection-expansion}
\end{equation}

\subsection{Evaluation of the connection coefficients}
\label{sec:coefficients}
The solutions for $V_0$ give $A_0$ through their Wronskian and $A_1$
through their product in Eq.~\eqref{eq:connection-expansion}.
To evaluate the integral for $A_1$, we first choose Bessel orders for which
the two halves of the contour give convergent real integrals.

Put $\nu=1/2+\varepsilon/6$ and $\phi_{\mathrm{H}}=\pi\nu/2+\pi/4$. The Hankel
asymptotics
$H^{(1,2)}_\nu(x)\sim\sqrt{2/(\pi x)}\,e^{\pm \ii(x-\pi\nu/2-\pi/4)}$
fix both the amplitude and the phase of the normalized inverse-square
solutions,
\begin{equation*}
f_R^{(0)}(z)=\frac{\sqrt{\pi z}}2e^{\ii \phi_{\mathrm{H}}}H^{(1)}_\nu(z/2),\qquad
f_L^{(0)}(z)=\frac{\sqrt{-\pi z}}2e^{-\ii \phi_{\mathrm{H}}}H^{(2)}_\nu(-z/2),
\end{equation*}
so that each tends to $e^{\ii z/2}$ at its own end. Here
$-\pi<\arg z<0$ and $\arg(-z)=\arg z+\pi$, hence $\sqrt{-z}=\ii\sqrt z$
and $-z/2=e^{\ii \pi}(z/2)$. The continuation identity
[DLMF, Eq.~10.11.4]~\cite{DLMF}
\[
H^{(2)}_\nu(e^{\ii \pi}x)=e^{\ii \pi\nu}H^{(1)}_\nu(x)
+2\cos(\pi\nu)H^{(2)}_\nu(x)
\]
applies to $f_L^{(0)}$ with $x=z/2$. Its first term reproduces
$f_R^{(0)}$ because $\ii e^{\ii\pi\nu-2\ii\phi_{\mathrm{H}}}=1$.
At the right end of the contour we thus have
\[
 f_L^{(0)}\sim e^{\ii z/2}
        +2\ii\cos(\pi\nu)e^{-\ii z/2},\qquad
 f_R^{(0)}\sim e^{\ii z/2}.
\]
The common wave drops out of the Wronskian. Since
$W(e^{-\ii z/2},e^{\ii z/2})=\ii$, the second wave gives
\begin{equation}
A_0=-2\cos(\pi\nu)=2\sin(\pi\varepsilon/6).
\label{eq:A0}
\end{equation}

With $V_1=\varepsilon(1+\varepsilon)a_0 e^{\ii\pi/3}z^{-4/3}/6$
from Eq.~\eqref{eq:potential-local}, Eq.~\eqref{eq:connection-expansion} becomes
\begin{equation}
A_1=-\frac{\varepsilon(1+\varepsilon)a_0}{6}e^{\ii \pi/3}I_\nu,
\qquad
I_\nu=\int_{\Gamma_c}z^{-4/3}f_L^{(0)}f_R^{(0)}\,\dd z .
\label{eq:first-variation-integral}
\end{equation}
Deform $\Gamma_c$ to the real axis from below. For now take
$|\operatorname{Re}\nu|<1/3$ and $\nu\ne0$. At the origin the
connecting arc of radius $r_{\mathrm{arc}}$ contributes
$O(r_{\mathrm{arc}}^{2/3-2|\operatorname{Re}\nu|})$ and the real integrals
converge separately. The Hankel asymptotics make the end segments
vanish at infinity.

On the positive and negative half-axes put $z=2x$ and
$z=2xe^{-\ii\pi}$, respectively, with $x>0$. On the negative half-axis
$x$ runs from infinity to zero. Reversing these limits cancels the
minus sign in $\dd z=-2\,\dd x$, while $\sqrt{z}\sqrt{-z}=\ii z$
changes sign. The factor $z^{-4/3}$ acquires the phase
$\gamma_-=e^{4\pi\ii/3}$. Thus
\[
 I_\nu=\frac{\ii\pi 2^{2/3}}4\int_0^\infty x^{-1/3}
 \left[H_\nu^{(1)}(x)H_\nu^{(2)}(e^{\ii\pi}x)
       -\gamma_- H_\nu^{(2)}(x)H_\nu^{(1)}(e^{-\ii\pi}x)\right]\dd x .
\]
For noninteger $\nu$ use
\[
 H_\nu^{(1,2)}(x)=
 \frac{J_{-\nu}(x)-e^{\mp\ii\pi\nu}J_\nu(x)}{\pm\ii\sin(\pi\nu)},
 \qquad J_\nu(e^{\pm\ii\pi}x)=e^{\pm\ii\pi\nu}J_\nu(x).
\]
Collecting the coefficients of the three products, with
$M_{\mu\nu}=\int_0^\infty x^{-1/3}J_\mu(x)J_\nu(x)\,\dd x$, gives
\begin{align}
I_\nu=\frac{\ii\pi2^{2/3}}{4\sin^2(\pi\nu)}\big[&
(e^{\ii\pi\nu}-\gamma_- e^{-\ii\pi\nu})M_{\nu\nu}
+(e^{-\ii\pi\nu}-\gamma_- e^{\ii\pi\nu})M_{-\nu,-\nu}
\nonumber\\
&-2\cos(2\pi\nu)(1-\gamma_-)M_{\nu,-\nu}\big].
\label{eq:real-integrals}
\end{align}

For our weight $x^{-1/3}$ the Weber--Schafheitlin formula~\cite[Eq.~10.22.57]{DLMF} reads
\[
 M_{\mu\nu}=
 \frac{\Gamma(1/3)\Gamma(1/3+(\mu+\nu)/2)}
 {2^{1/3}\Gamma(2/3+(\nu-\mu)/2)\Gamma(2/3+(\mu-\nu)/2)
 \Gamma(2/3+(\mu+\nu)/2)} .
\]
The condition $\operatorname{Re}(\mu+\nu+1)>1/3$ for all three pairs
gives the strip used above. Extract the common factor
\[
C_{\mathrm{WS}}(\nu)=\frac{\Gamma(1/3)}{2^{1/3}\Gamma(2/3)^2
\Gamma(2/3-\nu)\Gamma(2/3+\nu)},
\]
and apply $\Gamma(a)\Gamma(1-a)=\pi/\sin(\pi a)$. The three integrals are
\[
 M_{\nu\nu}=\frac{\pi C_{\mathrm{WS}}(\nu)}{\sin(\pi/3+\pi\nu)},\qquad
 M_{-\nu,-\nu}=\frac{\pi C_{\mathrm{WS}}(\nu)}{\sin(\pi/3-\pi\nu)},\qquad
 M_{\nu,-\nu}=\frac{2\pi C_{\mathrm{WS}}(\nu)}{\sqrt3}.
\]
The sines in the denominators cancel because
\[
 e^{\pm\ii\pi\nu}-\gamma_- e^{\mp\ii\pi\nu}
 =2\ii e^{-\ii\pi/3}\sin(\pi/3\pm\pi\nu),\qquad
 1-\gamma_-=\ii\sqrt3\,e^{-\ii\pi/3}.
\]
The bracket in Eq.~\eqref{eq:real-integrals} reduces to
$4\ii\pi C_{\mathrm{WS}}(\nu)e^{-\ii\pi/3}[1-\cos(2\pi\nu)]$.
Using $1-\cos(2\pi\nu)=2\sin^2(\pi\nu)$ gives
\begin{equation}
I_\nu=\frac{2^{4/3}\pi^2\Gamma(1/3)e^{2\pi\ii/3}}
{\Gamma(2/3)^2\Gamma(2/3-\nu)\Gamma(2/3+\nu)}.
\label{eq:contour-integral}
\end{equation}

The physical range $1/2\le\nu\le2/3$ lies outside the strip where the
real integrals converge separately. The right-hand side of
Eq.~\eqref{eq:contour-integral} is entire in $\nu$ because $1/\Gamma$ is entire.
On the displaced contour the integrand is also entire in $\nu$ and,
on any compact set of orders, is bounded at both ends by
$C|z|^{-4/3}$. The identity theorem therefore extends the expression
for the full contour integral in Eq.~\eqref{eq:contour-integral} to the physical
orders.

Inserting Eq.~\eqref{eq:contour-integral} into
Eq.~\eqref{eq:first-variation-integral} gives the coefficient $A_1$
in Eq.~(B5) of the article,
\begin{equation}
A_1(\varepsilon)=
\frac{K\varepsilon}{\Gamma((1-\varepsilon)/6)
\Gamma((1+\varepsilon)/6)},\qquad
K=\frac{\pi^2 6^{2/3}\Gamma(1/3)}{10\Gamma(2/3)^2}.
\label{eq:A1}
\end{equation}
Two simplifications occur. The phases cancel,
$-e^{\ii\pi/3}e^{2\pi\ii/3}=1$, and the recurrence
$\Gamma(2/3+\nu)=\Gamma((7+\varepsilon)/6)
=\tfrac{1+\varepsilon}{6}\Gamma((1+\varepsilon)/6)$
removes the factor $1+\varepsilon$. The remaining
$2/3-\nu=(1-\varepsilon)/6$ supplies the other gamma function.

To see that $g=2A_1/A_0$ decreases, reuse $\kappa=\varepsilon/6$ from
Sec.~\ref{sec:potential}. The Weierstrass products for
$\Gamma(1/6+\kappa)\Gamma(1/6-\kappa)$ and for $\sin(\pi\kappa)$ give
\[
\frac{g(\varepsilon)}{g(0)}=\prod_{n=0}^\infty
\frac{1-\kappa^2/(n+1/6)^2}{1-\kappa^2/(n+1)^2}.
\]
For $0<\kappa<1/6$ every factor is positive and strictly decreasing,
since $(n+1/6)^{-2}>(n+1)^{-2}$. The product converges to a positive
value there and decreases strictly. Its first factor vanishes at
$\kappa=1/6$, that is at $\varepsilon=1$, in agreement with the exact
bare sweep.

Finally, $A_0/\varepsilon\to\pi/3$ and
$A_1/\varepsilon\to K/\Gamma(1/6)^2$ at perfect calibration.
The duplication formula
$\Gamma(1/6)\Gamma(2/3)=2^{2/3}\sqrt{\pi}\,\Gamma(1/3)$ gives
$g(0)=6K/[\pi\Gamma(1/6)^2]=6a_0/\Gamma(1/3)$, in agreement with
the independent calculation from the curvature in Appendix~B.3.

Since $A_0/\varepsilon$ stays positive on $[0,1]$ by continuous extension,
we can divide Eq.~\eqref{eq:connection-expansion} by $A_0$ for
$\varepsilon>0$ without losing uniformity. Squaring the modulus gives
\[
 R=4\sin^2(\pi\varepsilon/6)
 \left[1+g(\varepsilon)\delta^{2/3}+O(\delta)\right],
 \qquad g(\varepsilon)=2A_1/A_0 .
\]
Here the square of the first correction is $O(\delta^{4/3})$.
At $\varepsilon=0$ the excitation vanishes exactly. The limit of
$R/\varepsilon^2$ at fixed $\delta$ equals $|\mathcal J_\delta|^2/\PLZ$
by Appendix~A of the article.

\subsection{Relation to Olver's fractional-transition theory}
Olver's theory of fractional transition points~\cite{olver1977}
explains the scale of the correction. We use the subscript
$\mathrm{Ol}$ for his parameters. With $q=\delta z$ and
$\kappa(\kappa+1)=\nu^2-1/4$, Eq.~(B1) of the article becomes
\[
 \frac{\dd^2\varphi}{\dd q^2}
 =\left[u_{\mathrm{Ol}}^2+\frac{\nu^2-1/4}{q^2}
                 +\frac{\psi_{\mathrm{Ol}}(q)}{q}\right]\varphi,
 \quad u_{\mathrm{Ol}}=\frac{\ii}{2\delta},\qquad
 \psi_{\mathrm{Ol}}(q)=q\left[U(s_*+q)-\frac{\kappa(\kappa+1)}{q^2}\right].
\]
This is Olver's Eq.~(6.01) with $\zeta_{\mathrm{Ol}}=q$ and
$\mu_{\mathrm{Ol}}=2$. His Sec.~6 allows the fractional power
$\psi_{\mathrm{Ol}}(q)=O(\varepsilon q^{-1/3})$ found in
Sec.~\ref{sec:potential}. It corresponds to $\rho_{\mathrm{Ol}}=2/3$
in his Eq.~(4.01), giving the scale
$|u_{\mathrm{Ol}}|^{-2\rho_{\mathrm{Ol}}/\mu_{\mathrm{Ol}}}=O(\delta^{2/3})$
[see also his final Remark~(ii) on complex variables].
To obtain the correction to the measured population one must also
match the waves to the two levels and retain the factor $\varepsilon$
in the amplitude error. Equations~\eqref{eq:connection-expansion},
\eqref{eq:A0}, and~\eqref{eq:A1} give these results for the present sweep.

\subsection{Gain tolerance from the curvature for small target fractions}
\label{sec:curvature-uniform}
At a given sweep rate, let $\varepsilon_r$ be the first positive
gain error at which $R=r$. The curvature
$\chi=\lim_{\varepsilon\to0}P_{1-\varepsilon}/\varepsilon^2$ gives the
estimate $\widehat\varepsilon_r=\sqrt{r\PLZ/\chi}$. For small $r$
its relative error is $O(r)$ with one error constant for all $\delta>0$. We establish this by
bounding both the normalized linear response and the higher-order
terms in the transition amplitude uniformly in the sweep rate.

\subsubsection*{Bounds on the normalized linear response}
In Appendix~A the outgoing amplitude is
$c_+(+\infty)=-\varepsilon \mathcal J_\delta+O(\varepsilon^3)$.
We use the same normalized response $j_\delta=\mathcal J_\delta/\sqrt{\PLZ}$.
With $\tau=\sinh u$ and $\Phi$ as in Sec.~\ref{sec:contour},
\[
\mathcal J_\delta=\frac12\int_{\mathbb R}
\frac{\exp[\ii\Phi(u)/\delta]}{\cosh u}\,\dd u .
\]
The same integral occurs in first-order adiabatic perturbation theory
for the bare sweep~\cite[arXiv v2, Eq.~(26)]{degrandi2010}. In the $u$
plane shift the path to $\operatorname{Im}u=\pi/2$, passing below the
pole at $\ii\pi/2$. On the intervening strip
$\operatorname{Im}\Phi\geq0$, and $1/\cosh u$ decays on the vertical end
segments. On the shifted line $u=x+\ii\pi/2$ the phase is
$\ii\pi/2+x-\sinh(2x)/2$ and $1/\cosh u=-\ii/\sinh x$. The indentation
traverses a lower semicircle from left to right. The residue of
$1/\cosh u$ there is $-\ii$, contributing $\pi\sqrt{\PLZ}/2$ to
$\mathcal J_\delta$. On the straight parts the phases at $x$ and
$-x$ have opposite real parts. Pairing these contributions and
dividing by $\sqrt{\PLZ}$ gives
\[
 j_\delta=\frac{\pi}{2}-\int_0^\infty
 \frac{\sin\!\left[(\tfrac12\sinh(2x)-x)/\delta\right]}{\sinh x}\,\dd x .
\]
The substitution $y=\tfrac12\sinh(2x)-x$ has
$\dd y/\dd x=2\sinh^2x$, so
\begin{equation}
j_\delta=\frac{\pi}{2}-\int_0^\infty h(y)\sin(y/\delta)\,\dd y,
\qquad y=\tfrac12\sinh(2x)-x,\quad h(y)=\frac{1}{2\sinh^3x},\quad x>0 .
\label{eq:normalized-response}
\end{equation}

The upper bound follows from positivity of the sine integral with
weight $h$. For the lower bound we use the complementary weight
$\widetilde h(y)=1/(3y)-h(y)$. Both weights decrease, which allows
us to pair adjacent half-periods in each integral.

\begin{responselemma}[Sharp bounds on the normalized response]
For every finite sweep rate $\delta>0$,
\[
\frac{\pi}{3}<j_\delta=\sqrt{\chi(\delta)/\PLZ(\delta)}<\frac{\pi}{2}.
\]
The lower and upper endpoints are the limits as $\delta\to0$ and
$\delta\to\infty$, respectively.
\end{responselemma}

\begin{proof}
Since $y=\sinh x\cosh x-x$, we have $\dd y/\dd x=2\sinh^2 x$. The
difference $4\sinh x(\cosh x-1)-3y(x)$ vanishes at zero and has
derivative $2(\cosh x-1)^2>0$ for $x>0$, so
\[
3y<4\sinh x(\cosh x-1)
=\frac{4\sinh^3 x}{1+\cosh x}
\leq\frac{2\sinh^3 x}{\sqrt{\cosh x}} .
\]
The middle expression is at most $2\sinh^3x$, which gives
$\widetilde h>0$. The last bound, equivalent to
$(\sqrt{\cosh x}-1)^2\geq0$, gives on squaring
$9y^2<4\sinh^6x/\cosh x$, that is
\[
\frac{\dd\widetilde h}{\dd y}
=-\frac{1}{3y^2}+\frac{3\cosh x}{4\sinh^6 x}<0 ,
\]
so $\widetilde h$ decreases. Both $h$ and $\widetilde h$ therefore
decrease strictly to zero and lie below $1/(3y)$. Their sine integrals
converge at the origin by this bound and at infinity by Dirichlet's
test.

For either weight $h_*$, put $L_\delta=\pi\delta$. Since
$\sin((y+L_\delta)/\delta)=-\sin(y/\delta)$, each pair of adjacent half-periods
contributes
\[
\int_{2nL_\delta}^{(2n+1)L_\delta}[h_*(y)-h_*(y+L_\delta)]\sin(y/\delta)\,\dd y>0
\qquad(n=0,1,\ldots),
\]
the bracket being positive because $h_*$ decreases. Hence
$\int_0^\infty h(y)\sin(y/\delta)\,\dd y>0$ and $j_\delta<\pi/2$. Using
$\int_0^\infty\sin(y/\delta)\,\dd y/y=\pi/2$, so that
$\pi/2-\tfrac13\cdot\pi/2=\pi/3$, Eq.~\eqref{eq:normalized-response} also reads
\[
j_\delta=\frac{\pi}{3}+
\int_0^\infty\widetilde h(y)\sin(y/\delta)\,\dd y ,
\]
and the same pairing gives $j_\delta>\pi/3$. In particular
$\mathcal J_\delta>0$, so $\chi=|\mathcal J_\delta|^2$ identifies
$j_\delta=\sqrt{\chi/\PLZ}$.

Both constants are attained in the limit. Substituting $y=\delta \omega$,
\[
\int_0^\infty h(y)\sin(y/\delta)\,\dd y
=\int_0^\infty\big[\delta \omega\,h(\delta \omega)\big]\frac{\sin \omega}{\omega}\,\dd \omega .
\]
The slow limit probes $y\to0$, where $y h(y)\to1/3$. The fast limit
probes $y\to\infty$, where $y h(y)\to0$. At each fixed $\omega$ the bracket
accordingly tends to $1/3$ or to zero, and it never exceeds $1/3$. The
tail from $\omega_{\mathrm{cut}}>0$ is bounded in modulus by
$2\delta h(\delta \omega_{\mathrm{cut}})\leq2/(3\omega_{\mathrm{cut}})$, uniformly in $\delta$. The sine
integral of $h$ thus tends to $\pi/6$ as $\delta\to0$ and to zero as
$\delta\to\infty$.
\end{proof}

\subsubsection*{Approach to the fast limit}
The tail $h(y)=\tfrac12 y^{-3/2}+O(y^{-5/2}\log y)$ gives a check
on Eq.~(A4) of the article. The difference $h(y)-\tfrac12 y^{-3/2}$
has finite first absolute moment, including at the origin since
$h(y)<1/(3y)$. Its sine integral is therefore $O(\delta^{-1})$
by $|\sin(y/\delta)|\leq y/\delta$. The leading term gives
\[
 \frac{\pi}{2}-j_\delta
 =\frac{1}{2\sqrt\delta}\int_0^\infty\frac{\sin\omega}{\omega^{3/2}}\,
 \dd\omega+O(\delta^{-1})
 =\sqrt{\frac{\pi}{2\delta}}+O(\delta^{-1}).
\]

\subsubsection*{Uniform accuracy of the gain tolerance}
It remains to bound the nonlinear response. The series for $c_+(+\infty)$
in Appendix~A contains only odd powers of $\varepsilon$, with coefficients bounded
in modulus by $(\pi/2)^n/n!$ at order $n$. Thus at fixed $\delta$ the
normalized amplitude $\widetilde c_+(\varepsilon)=c_+(+\infty)/\sqrt{\PLZ}$
is odd and entire in the signed gain error. To bound it on the disk
$|\varepsilon|\leq1$ uniformly in $\delta$, we use the displaced
contour for slow sweeps and real-time propagation for the remaining
sweep rates. At small $\delta$ the potential bounds leading to
Eq.~\eqref{eq:potential-l1} apply on that disk, since
$|\varepsilon|^2\leq|\varepsilon|$ there, and give a common bound on
$\|V\|_1$. By Appendix~B, $c_+(+\infty)=-\ii B_+$, hence
$\widetilde c_+=-W[V]$. In the argument of Sec.~\ref{sec:variation}
we may also compare $f_R$ directly with the free left wave $e^{\ii z/2}$.
Since $W[0]=0$, Eq.~\eqref{eq:wronskian-variation} then gives
\[
 W[V]=-\int_{\Gamma_c}V(z)e^{\ii z/2}f_R(z)\,\dd z,\qquad
 |W[V]|\leq C\|V\|_1 .
\]
At $\delta\geq\delta_0>0$ the
real-time ordered series of Appendix~A gives
$|\widetilde c_+|\leq\exp[\pi/2+\pi/(2\delta_0)]$, with $\delta_0$
fixed at a value for which the two estimates overlap.

Cauchy's estimates on $|\varepsilon|=1$ now bound each Taylor
coefficient of the normalized amplitude by the same constant. Thus
\[
 \widetilde c_+=-j_\delta\varepsilon+O(\varepsilon^3),\qquad
 \partial_\varepsilon\widetilde c_+=-j_\delta+O(\varepsilon^2)
\]
uniformly in $\delta$. For real $\varepsilon$ the surviving fraction
is $R=|\widetilde c_+|^2$.
Since $j_\delta>\pi/3$, we can choose $\varepsilon_*>0$ independent of
$\delta$ such that, for $0<\varepsilon\leq\varepsilon_*$,
\[
 R=j_\delta^2\varepsilon^2+O(\varepsilon^4)
     \geq\frac{\pi^2}{18}\varepsilon^2,\qquad
 \partial_\varepsilon R=2j_\delta^2\varepsilon+O(\varepsilon^3)>0.
\]
Every target $0<r<\pi^2\varepsilon_*^2/18$ is therefore reached
exactly once in this interval. At this first crossing
$\varepsilon_r^2\leq18r/\pi^2$. Substituting this bound into
$r=j_\delta^2\varepsilon_r^2[1+O(\varepsilon_r^2)]$ and using
$j_\delta^2=\chi/\PLZ$ gives
\begin{equation}
\varepsilon_r(\delta)=\sqrt{\frac{r\PLZ(\delta)}{\chi(\delta)}}\,
[1+O(r)]\qquad(r\to0),
\end{equation}
with an error constant independent of the sweep rate.

\section{Local residue and the physical monodromy}
\label{sec:monodromy}
In the contour-matching argument for the adiabatic gauge potential
phase~\cite[Sec.~III]{cardoso2024}, Cardoso applies the exponential of the residue at $\tau=\ii$ to the
asymptotic spinor. To compare the two matrices in a common basis,
we transport the local solutions to a fixed base point. At $\eta=1$
the exact evolution gives an explicit comparison.

Let $\zeta_\tau=\tau-\ii$ be the local time coordinate, distinct from
the phase displacement $q=s-s_*$ of Sec.~\ref{sec:two-level}.
Dividing the fixed-basis equation [Eq.~(1) of the article] by $\ii\delta$
and using $1+\tau^2=\zeta_\tau(2\ii+\zeta_\tau)$ gives
$\dd\psi/\dd\tau=\mathsf A\psi$ with
\begin{equation*}
 \mathsf A=\frac{\Lambda_\eta}{\zeta_\tau}+\mathsf A_{\mathrm{reg}}(\zeta_\tau),
 \qquad \Lambda_\eta=\frac\eta4\sigma_y,\qquad
 \mathsf A_{\mathrm{reg}}(0)=-\frac{\ii}{\delta}(\sigma_x+\ii\sigma_z)
 +\frac{\ii\eta}{8}\sigma_y .
\end{equation*}
At $\eta=0$ the pole is absent and the Hamiltonian is entire, so take
$0<\eta\leq1$. The residue eigenvalues are $\pm\eta/4$. Their difference
$\eta/2$ lies in $(0,1/2]$. Since it is not an integer, the local
Frobenius solutions contain no logarithms. Their fundamental matrix
is $Y_{\mathrm{F}}=L(\zeta_\tau)\zeta_\tau^{\Lambda_\eta}$, where $L$ is
analytic and $L(0)=I$. A counterclockwise circuit about $\tau=\ii$
increases $\log\zeta_\tau$ by $2\pi\ii$, so
\[
  Y_{\mathrm{F}}\longmapsto Y_{\mathrm{F}} M_{\mathrm{loc}},\qquad
  M_{\mathrm{loc}}=e^{2\pi\ii\Lambda_\eta}=e^{\ii\pi\eta\sigma_y/2}.
\]
The columns of $Y_{\mathrm{F}}$ express these solutions in the fixed
basis. For a spinor at a base point $\tau$ near the pole the same
circuit therefore acts by
\begin{equation}
 M(\tau)=Y_{\mathrm{F}}M_{\mathrm{loc}}Y_{\mathrm{F}}^{-1}
        =L(\zeta_\tau)M_{\mathrm{loc}}L(\zeta_\tau)^{-1}.
\end{equation}
The factor $\zeta_\tau^{\Lambda_\eta}$ drops out because it commutes
with $M_{\mathrm{loc}}$.

The effect of $L$ already appears to first order. Set
$\Sigma=\sigma_x+\ii\sigma_z$ and $L=I+\zeta_\tau L_1+O(\zeta_\tau^2)$.
Substitution in $Y_{\mathrm{F}}'=\mathsf A Y_{\mathrm{F}}$ gives
$L_1-[\Lambda_\eta,L_1]=\mathsf A_{\mathrm{reg}}(0)$.
Using $[\sigma_y,\Sigma]=-2\Sigma$, we find
\begin{align*}
 L_1&=-\frac{\ii\Sigma}{\delta(1+\eta/2)}+\frac{\ii\eta}{8}\sigma_y,\\
 M(\tau)&=M_{\mathrm{loc}}+\zeta_\tau[L_1,M_{\mathrm{loc}}]+O_\delta(\zeta_\tau^2)
 =M_{\mathrm{loc}}+\frac{2\zeta_\tau\sin(\pi\eta/2)}{\delta(1+\eta/2)}\Sigma
 +O_\delta(\zeta_\tau^2).
\end{align*}
For every $0<\eta\leq1$ the linear term is nonzero and its coefficient
is proportional to $1/\delta$.

For a loop based at a distant point $\tau_b$, let $\tau_{\mathrm{circ}}$ be the
starting point of a small circle around $\ii$ and let
$U_\eta(\tau_b,\tau_{\mathrm{circ}})$ propagate the fixed-basis spinor back along the
connecting path. Then $M(\tau_b)=C_bM_{\mathrm{loc}}C_b^{-1}$ with
$C_b=U_\eta(\tau_b,\tau_{\mathrm{circ}})L(\tau_{\mathrm{circ}}-\ii)$.
The residue fixes the eigenvalues and the trace of $M(\tau_b)$.
Its individual channel entries also depend on transport between the
fixed base point and the small circle, even as its radius tends to zero.

At $\eta=1$ the rotating-frame equation is diagonal. With
$\mathcal U(\tau)=e^{-\ii\theta\sigma_y/2}$ as in Sec.~II of the article, a fundamental
matrix of the original spinor equation is
\begin{equation*}
Y(\tau)=\mathcal U e^{-\ii s(\tau)\sigma_z/(2\delta)},\qquad
\frac{\dd\theta}{\dd\tau}=-(1+\tau^2)^{-1},\quad\theta(0)=\pi/2 .
\end{equation*}
Continue counterclockwise around $\tau=\ii$, excluding $-\ii$. The
half-spacing $E=\sqrt{1+\tau^2}$ changes sign, and the change in
$\theta$ is $-\oint\dd\tau/(1+\tau^2)=-\pi$. Since $\dd s/\dd\tau=2E$,
the continued phase has the form $\text{const.}-s$. It must have
the same value $s(\ii)=\ii\pi/2$ at the branch point. Thus
\[
 E\mapsto-E,\qquad \theta\mapsto\theta-\pi,\qquad s\mapsto\ii\pi-s .
\]
Here $\mathcal U\mapsto\mathcal U\,\ii\sigma_y$. The continued
fundamental matrix is
\[
Y_{\mathrm{cont}}=\mathcal U\,\ii\sigma_y\,
e^{[\pi/(2\delta)+\ii s/(2\delta)]\sigma_z},
\]
and $M(\tau)=Y_{\mathrm{cont}}Y^{-1}$ gives
\begin{align}
M(\tau)&=\mathcal U\,\ii\sigma_y\,
e^{[\pi/(2\delta)+\ii s(\tau)/\delta]\sigma_z}\mathcal U^{-1},\notag\\
M(0)&=\sigma_z\sinh\frac{\pi}{2\delta}
+\ii\sigma_y\cosh\frac{\pi}{2\delta}
\;\ne\;\ii\sigma_y=M_{\mathrm{loc}} .
\end{align}
The matrices $M(0)$ and $M_{\mathrm{loc}}$ both have zero trace and
square to $-I$. They thus have the same eigenvalues $\pm\ii$, as
required by the change of basis. At $\tau=0$ the off-diagonal magnitudes of $M$ are
$\cosh[\pi/(2\delta)]$. As $\tau\to+\infty$ they tend to
$e^{\mp\pi/(2\delta)}=\PLZ^{\pm1/2}$, the bare Landau--Zener amplitude
scale and its inverse. The dependence of $M(0)$ on $\delta$ rules out
a fixed change of basis, independent of the sweep rate, that would
identify it with $M_{\mathrm{loc}}$.

The loop calculation thus requires a connection matrix to recover the
monodromy in the measured channels. On the physical path from
$\tau=-\infty$ to $+\infty$, the rotating-frame equation is diagonal
at $\eta=1$ and gives $P_1=0$ exactly.

\section{The spectral action has no linear control term}
\label{sec:action}
In Cardoso's contour construction the dynamical contribution to the
transition probability is $\exp[-2D(\alpha)/\delta]$. Here $\alpha=\eta\delta/2$
is the peak magnitude of the counterdiabatic coupling in units of $\Delta$.
Let $e_0,e_1$ be the lower and upper eigenvalues of the full
dimensionless Hamiltonian $h_\eta$ in Eq.~(1) of the article. Its
instantaneous spacing and the imaginary spectral action used in
Appendix~A of Ref.~\cite{cardoso2024} are
\begin{equation*}
 e_1-e_0=\frac{2\sqrt{(1+\tau^2)^3+\alpha^2}}{1+\tau^2},
 \qquad
 D(\alpha)=\operatorname{Im}\int_0^{\tau_{\mathrm{tp}}}(e_1-e_0)\,\dd\tau,
 \qquad \tau_{\mathrm{tp}}=\ii\sqrt{1+\alpha^{2/3}} .
\end{equation*}
The spacing is positive on the real axis and is continued to the
turning point $\tau_{\mathrm{tp}}$ around the pole at $\tau=\ii$.
For the bare sweep, $D(0)=2\int_0^1\sqrt{1-y^2}\,\dd y=\pi/2$,
so the dynamical factor reduces to $e^{-\pi/\delta}$.

At fixed gain, a linear term $D'(0^+)\alpha$ in $D$ would multiply
the bare exponential by $\exp[-\eta D'(0^+)]$ as $\delta\to0$. Cardoso obtains
$e^{2\eta/3}$ in the dynamical factor in Appendix~A and
$e^{-2\eta/3}$ in the final probability~\cite[Eq.~(47)]{cardoso2024},
which also contains the geometric contribution. The action calculation
below gives $D'(0^+)=0$. Its first change is of order $\alpha^{5/3}$ and
therefore enters the exponent at order $\delta^{2/3}$ for fixed gain.

On the chosen branch the gap has residue $-\ii\alpha$ at $\tau=\ii$.
A semicircular indentation around this pole contributes a real number
$\pm\pi\alpha$ to the integral of the gap. Its imaginary part $D$ is
therefore the same for either indentation and can be evaluated as a
principal value on the imaginary axis. Write $\beta=\alpha^{2/3}$,
put $\tau=\ii y$, and set $\rho=1-y^2$ as in Appendix~B of the article.
With $\dd y=-\dd\rho/(2\sqrt{1-\rho})$ the endpoints become $1$ and
$-\beta$. Retaining the sign of $1/\rho$ across the pole gives
\begin{equation}
D(\alpha)=\operatorname{PV}\int_{-\beta}^{1}
\frac{\sqrt{\rho^3+\alpha^2}}{\rho\sqrt{1-\rho}}\,\dd \rho .
\label{eq:action-pv}
\end{equation}
Symmetric cutoffs $y=1\mp d_y$ give $\rho_\pm=\pm 2d_y-d_y^2$.
The resulting shift from a symmetric principal value in $\rho$ is
proportional to $\alpha\log[(2+d_y)/(2-d_y)]$, which tends to zero.

The scale of the contribution near the pole is easiest to see by
putting $\rho=\beta x$ in Eq.~\eqref{eq:action-pv}. The differential
under the integral becomes
\[
 \alpha\,\frac{\sqrt{1+x^3}}{x\sqrt{1-\beta x}}\,\dd x .
\]
The region $|x|=O(1)$ can therefore contribute at order $\alpha$,
precisely the order that would change the limiting prefactor. The
expansion in $\beta/\rho$ fails here on both sides of the pole.

We can isolate this contribution by differentiating the full
action. For $\alpha>0$ first subtract the singular part $\alpha/\rho$
under the integral and add back its principal value
$\alpha\log(1/\beta)$. The resulting integrand tends to $\alpha/2$
as $\rho\to0$. Its integral over $-\beta\leq\rho\leq 2\beta$ is
$O(\alpha)$ by the preceding rescaling. On $2\beta\leq\rho\leq1$
the original integrand is bounded by $C\sqrt{\rho/(1-\rho)}$.
These estimates give continuity at $\alpha=0$.

The original integrand vanishes at the moving lower endpoint
$\rho=-\beta$, and its derivative there has an integrable inverse
square-root singularity. Differentiating with symmetric cutoffs at
$\rho=0$ and then rescaling gives
\[
 D'(\alpha)=\operatorname{PV}\int_{-\beta}^{1}
 \frac{\alpha\,\dd\rho}{\rho\sqrt{\rho^3+\alpha^2}\sqrt{1-\rho}}
 =\operatorname{PV}\int_{-1}^{1/\beta}
 \frac{\dd x}{x\sqrt{1+x^3}\sqrt{1-\beta x}} .
\]
To evaluate the first two terms, use
$(1-\beta x)^{-1/2}=1+\beta x/2+O(\beta^2 x^2)$ up to $x=1/(2\beta)$.
The constant term gives
\[
 \operatorname{PV}\int_{-1}^{\infty}\frac{\dd x}{x\sqrt{1+x^3}}
 =\left.\frac13\log\left|
 \frac{\sqrt{1+x^3}-1}{\sqrt{1+x^3}+1}\right|\right|_{-1}^{\infty}=0.
\]
Indeed, the primitive vanishes at both outer endpoints, and its
$\log|x|$ singularities cancel in the principal value. The next
term cancels the factor $1/x$ and gives an ordinary integral.
The integrated Taylor error is bounded by
$C\beta^2\int_{-1}^{1/(2\beta)}|x|\,\dd x/\sqrt{1+x^3}=O(\beta^{3/2})$.
The same order follows on $1/(2\beta)<x<1/\beta$ by putting
$\rho=\beta x$, and for the two tails added when extending the
expanded integrals to infinity. Thus
\begin{align}
 D'(\alpha)&=\frac{\beta}{2}J_D+O(\beta^{3/2}),\qquad
 J_D=\int_{-1}^{\infty}\frac{\dd x}{\sqrt{1+x^3}}
 =\frac{\Gamma(1/3)\Gamma(1/6)}{2\sqrt\pi},\notag\\
 D(\alpha)&=\frac{\pi}{2}+L_D\alpha^{5/3}+O(\alpha^2),\qquad
 L_D=\frac{3J_D}{10}=\frac{3\Gamma(1/3)\Gamma(1/6)}{20\sqrt\pi}.
\end{align}
For $J_D$ the substitution $|x|^3=t$ on each side of zero gives
$[\mathrm B(1/3,1/2)+\mathrm B(1/3,1/6)]/3$, where $\mathrm B$ is the
beta function. Integrating $\beta/2=\alpha^{2/3}/2$ gives the factor
$3/10$ in $L_D$. In particular $D'(0^+)=0$. At fixed gain the first
change in the exponent is $-2L_D\alpha^{5/3}/\delta=O(\delta^{2/3})$.

The difficulty with the second integral in Ref.~\cite[Eq.~(A4)]{cardoso2024}
can now be seen directly. Factoring $\rho+\beta$ out of
$\rho^3+\alpha^2$ leaves the square root
$\sqrt{\rho^2-\beta\rho+\beta^2}=\beta\sqrt{1-x+x^2}$.
Throughout that interval $-1<x<0$, so $|\beta/\rho|=1/|x|>1$.
Expanding in $\beta/\rho$ there and neglecting the region
$\rho=O(\beta)$ on the first interval omits terms of order $\alpha$.
The isolated integral in Ref.~\cite[Eq.~(A5)]{cardoso2024} does give
\[
\int_1^{\sqrt{1+\beta}}\sqrt{1-y^2+\beta}\,\dd y
=\alpha/3+O(\alpha^{5/3}),
\]
but its linear term cancels in the full action. The correction to $R$
follows from the connection calculation in Sec.~\ref{sec:coefficients}.

\section{Propagation of the two levels and numerical accuracy}
\label{sec:numerics}

For slow sweeps even the bare probability may be too small to
represent in double precision. At $\delta=0.001$, for example,
$\log_{10}\PLZ\simeq-1364.4$. Both propagators therefore work on
displaced contours in complex time, where we can factor out the
Landau--Zener exponential and calculate the surviving fraction
$R=P_\eta/\PLZ$ directly. For small gain errors it is also convenient
to use $R_{\mathrm{red}}=R/\varepsilon^2$, with $R_{\mathrm{red}}=\chi/\PLZ$
at $\varepsilon=0$ by continuous extension. In the archived probability
grid the columns \texttt{C} and \texttt{F} contain $R$ and
$R_{\mathrm{red}}$, respectively~\cite{flegel2026data}.

In the reference calculation we write the fixed-basis Hamiltonian as
$h_\eta(\tau)=\sigma_x+\tau\sigma_z-\eta\delta\sigma_y/[2(1+\tau^2)]$
and put $E=\sqrt{1+\tau^2}$ and $s=\tau E+\operatorname{arsinh}\tau$.
Removing the free phase of the lower level gives
$\widetilde\psi=e^{-\ii s/(2\delta)}\psi$ and
$\ii\delta\,\dd\widetilde\psi/\dd\tau=(h_\eta+EI)\widetilde\psi$,
where $I$ is the identity. We integrate along
$s=x_s+\ii h_s$ with $h_s=\pi/2-c\delta$, propagating the inverse
coordinate by $\dd\tau/\dd x_s=(2E)^{-1}$. At $s=s(T_\tau)+\ii h_s$
we expand the outgoing lower solution in $1/\tau$ through order
$\tau^{-N_\tau}$. Here $T_\tau$ specifies the real starting value
before the shift in $s$. To generate the coefficients, divide the
equation for $\widetilde\psi$ by $\tau$, expand $E/\tau=\sqrt{1+\tau^{-2}}$
on the outgoing branch and match powers of $1/\tau$, starting with
\[
 \widetilde\psi=\binom{0}{1}-\frac{1}{2\tau}\binom{1}{0}+O(\tau^{-2}).
\]

At each grid point we use two choices of endpoint, series order,
contour offset and relative tolerance for the DOP853 integrator,
\[
 (T_\tau,N_\tau,c,\mathrm{rtol})=(6,40,1,5\times10^{-14})
 \quad\text{and}\quad (8,48,1.7,3\times10^{-14}).
\]
The archive uses the second choice as the reference. The absolute
tolerance is $\mathrm{rtol}/100$. We prepare the boundary data at
80-digit precision and propagate in binary64 arithmetic.

Reflection about the contour midpoint gives both solutions from a
single integration. Write $\tau_c(x_s)=\tau(x_s+\ii h_s)$ for the inverse map
on this contour. Then $\tau_c(-x_s)=-\tau_c(x_s)^*$, and
\[
 h_\eta(-\tau^*)=\sigma_x[h_\eta(\tau)]^*\sigma_x .
\]
Choosing the phase of the incoming lower solution to match the
reflection gives $\widetilde\psi_L(x_s)=\sigma_x\widetilde\psi_R(-x_s)^*$.
Before applying this relation at $x_s=0$ we correct the small drift
of the integrated inverse coordinate. We solve $s(\tau_c(0))=\ii h_s$
independently and take one first-order Taylor step in $\tau$ to
evaluate the spinor at that point. The determinant at the midpoint is
\begin{align*}
 W_{\mathrm{mid}}&=\det\big(\sigma_x\widetilde\psi_R(0)^*,\widetilde\psi_R(0)\big)
 =|\widetilde\psi_{R,2}(0)|^2-|\widetilde\psi_{R,1}(0)|^2,\\
 \det(\psi_L,\psi_R)&=e^{-h_s/\delta}W_{\mathrm{mid}}.
\end{align*}
The difference of squared moduli comes from reflection. Since $h_\eta$
is traceless, the determinant of the original spinors is constant.
As $\tau\to+\infty$, $\psi_R$ approaches a unit lower wave. The
determinant therefore selects the outgoing upper coefficient of $\psi_L$ up
to a phase, as in Appendix~B of the article. The incoming lower wave
also has unit amplitude. Thus $P_\eta=|\det(\psi_L,\psi_R)|^2$, giving
\[
 R=e^{(\pi-2h_s)/\delta}|W_{\mathrm{mid}}|^2=e^{2c}|W_{\mathrm{mid}}|^2 .
\]

We check the propagation and the asymptotic boundary data separately.
Multiplying the original Schr\"odinger equation by $1+\tau^2$ gives a
Taylor recurrence suitable for arbitrary-precision propagation with
the same asymptotic boundary expansion. At $(\delta,\varepsilon)=(0.001,0.001)$ we
take $T_\tau=6$, $N_\tau=80$, and $c=1$, and propagate with a
degree-48 Taylor polynomial at 55-digit precision. An independent
interaction-picture calculation on the real axis uses a
boundary expansion in $\delta$ and hence also tests the initialization.
It agrees with the
contour value at $\delta=.3$, $\varepsilon=.5$ within $10^{-10}$
in relative terms. At $\delta=.1$ its relative discrepancy is
$10^{-9}$--$10^{-8}$ even though the norm is conserved to about
$10^{-14}$. This illustrates the difference between norm conservation
and relative accuracy in a weakly populated channel. We also vary $T_\tau$,
$N_\tau$, $c$, and the integrator tolerance one at a time, and check the
reflection formula by propagating from both ends. Matching at
$x_s/\delta=-2,0,2$ gives consistent determinants. Near perfect calibration
($\delta=.02$, $\varepsilon=10^{-8}$) we also compare with the linear
response integral, whose quadrature uncertainty is of order $10^{-12}$
for the normalized quantity.

\begin{figure}[tb]
\centering
\includegraphics[width=.97\textwidth]{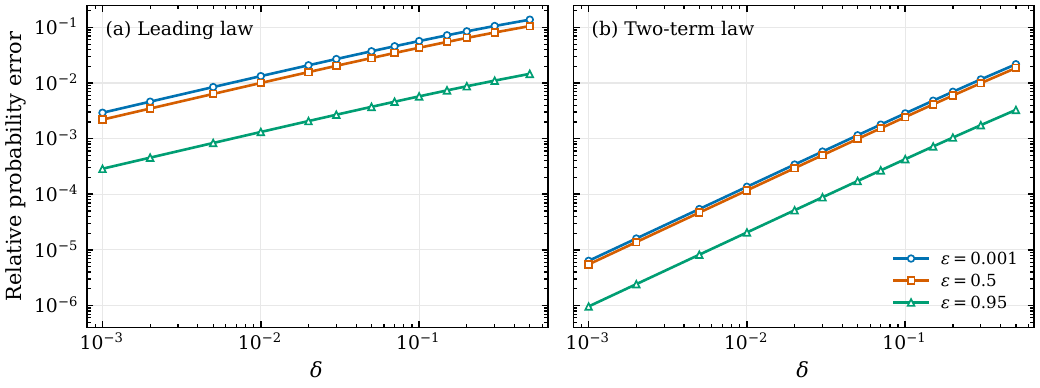}
\caption{Absolute relative errors in the excitation probability for
(a) the leading slow-sweep law and (b) the two-term law, using direct
propagation as the reference. Both panels have the same vertical scale.
Lines connect the sampled sweep rates at $\varepsilon=0.001$, $0.5$,
and $0.95$. At the smallest sampled sweep rate, including the
correction reduces the relative errors by factors of about 300 to 460.}
\label{fig:relative-errors}
\end{figure}

The reference grid is the Cartesian product of
\[
\begin{aligned}
\varepsilon&\in\{.001,.05,.2,.5,.8,.95,1\},\\
\delta&\in\{.001,.002,.005,.01,.02,.03,.05,.07,.1,.15,.2,.3,.5\}.
\end{aligned}
\]
At the most demanding point $(\delta,\varepsilon)=(.001,.001)$ the audit
found a relative spread of $9.07\times10^{-10}$ under independent
parameter variations, and the arbitrary-precision Taylor result differs
from the reference by $2.50\times10^{-10}$. Both are far below the
two-term asymptotic error at that point, $6.35\times10^{-6}$, so the
comparison with the analytic law is not limited by the numerics. At the
opposite end, $\varepsilon=1$, the surviving fraction $R$ agrees with
one within $2.97\times10^{-13}$ across the archived grid.
Figure~\ref{fig:relative-errors} shows the two approximation errors on the same
scale.

\subsection{Independent propagation and the calibration limit}
\label{sec:radau}

The second calculation uses the instantaneous basis of Eq.~(2) of
the article. We set $u=\operatorname{arsinh}\tau=x+\ii h_u$,
$-T_u\leq x\leq0$, and use $s=\Phi(u)$ from Sec.~\ref{sec:contour}.
With $k=1/(2\delta)$, define $X(x)=k[\pi/2+\ii\Phi(u)]$ and choose
$0<h_u<\pi/2$ so that $X(0)=d$ with $0<d<\pi/(4\delta)$. We factor out the lower-level phase
and the gain error by writing the incoming solution in upper/lower order as
\[
 b=e^{\ii k\Phi(u)}\binom{\ii\varepsilon y_+}{y_-}
  =e^{-\pi/(4\delta)}e^{X(x)}\binom{\ii\varepsilon y_+}{y_-}.
\]
Using $\dd\tau/\dd x=\cosh u$ and $\dd\Phi/\dd x=2\cosh^2u$ in
Eq.~(2) gives the equations for the reduced amplitudes,
\[
 \frac{\dd y_+}{\dd x}=-4\ii k\cosh^2(u)y_++\frac{\ii y_-}{2\cosh u},
 \qquad
 \frac{\dd y_-}{\dd x}=\frac{\ii\varepsilon^2 y_+}{2\cosh u}.
\]
These equations remain regular at $\varepsilon=0$. At $x=-T_u$ we
initialize $(y_+,y_-)=(0,1)$, the asymptotic lower wave with its
phase removed. The right solution follows by reflection. Indeed,
$u(-x)=-u(x)^*$, so conjugation and $x\mapsto-x$ together leave the
reduced equations unchanged. The reduced amplitudes of the right
solution at $x$ are therefore $y_\pm(-x)^*$.

At $x=0$ write $y_\pm=y_\pm(0)$. Restoring the common factor with
$X(0)=d$ gives the two spinors
\[
 b_L(0)=e^{-\pi/(4\delta)+d}\binom{\ii\varepsilon y_+}{y_-},
 \qquad
 b_R(0)=e^{-\pi/(4\delta)+d}\binom{\ii\varepsilon y_+^*}{y_-^*}.
\]
The factor $\ii\varepsilon$ is the same in both columns because
reflection acts by conjugation on the \emph{reduced} amplitudes.
The two factors $e^{-\pi/(4\delta)}$ give $\sqrt{\PLZ}$, so
\[
 \frac{\det(b_L,b_R)}{\sqrt{\PLZ}}
 =\ii\varepsilon e^{2d}(y_+y_-^*-y_+^*y_-)
 =-2\varepsilon e^{2d}\operatorname{Im}(y_+y_-^*).
\]
The instantaneous basis rotation has unit determinant. As in the
fixed basis, the squared modulus of the determinant gives $P_\eta$.
Dividing by $\varepsilon^2\PLZ$ yields a formula valid by continuity
also at perfect calibration,
\[
 R_{\mathrm{red}}=\big[2e^{2d}\operatorname{Im}\{y_+(0)y_-(0)^*\}\big]^2 .
\]

For the grid comparison we used implicit Radau integration, $T_u=8$,
$d=0.75$, and relative and absolute integrator tolerances
$2\times10^{-11}$ and $2\times10^{-13}$. Across all 91 pairs the largest
relative difference from the archived $R_{\mathrm{red}}$ is $4.03\times10^{-10}$, at
$(\delta,\varepsilon)=(.002,.001)$. This difference measures
agreement between the two propagators on the recorded grid. We also
check the endpoint $\varepsilon=0$ by direct quadrature of the
linear-response integral on the same deformed contour.

\subsection{Gain tolerances from slow to fast sweeps}
At each sweep rate we increase $\varepsilon$ from zero in steps of
$\varepsilon_{\mathrm{slow}}/6$, where $\varepsilon_{\mathrm{slow}}(r)=(6/\pi)\arcsin(\sqrt r/2)$ is
the slow-limit tolerance. We locate the root of $\varepsilon^2R_{\mathrm{red}}=r$
by Brent's method in the first sampled interval that brackets the
target. Table~\ref{tab:settings} gives the tolerances for $r=0.01$.
The archive also gives $R$ at the slow-limit tolerance and at the
curvature estimate~\cite{flegel2026data}.

Over eight decades in $\delta$ the Radau solver uses
$d=\min(0.75,\pi/(8\delta))$ and $T_u=8+\max(0,\tfrac12\log\delta)$.
These choices keep the contour below the gap zero and the initial
state in the asymptotic region. The independent spinor solver uses
$T_\tau=8\sqrt{\max(1,\delta)}$, $c=\min(1.7,\pi/(4\delta))$, series
order 48, 80-digit boundary data, and the integrator tolerances of the
reference grid. At the 18 roots found by the Radau solver the spinor
calculation gives $|R-0.01|\leq1.03\times10^{-13}$. At $\delta=2$
real-axis propagation gives $R=0.0100000000$ at the threshold and
$0.0132408447$ at $\varepsilon_{\mathrm{slow}}$. Thus the population
at the slow-limit setting exceeds the target by $32.4084\%$.

At $\delta=2$ we can verify that the numerical search located the
first crossing. In the phase convention of Appendix~A the outgoing upper
amplitude is real, because in every odd term of the ordered series
reversing and negating the times conjugates the integrand.
By Appendix~A the coefficient of $\varepsilon^n$ has modulus at most
$(\pi/2)^n/n!$. Thus the derivative of the sum of all nonlinear terms
satisfies
\[
 \left|\partial_\varepsilon c_+(+\infty)+\mathcal J_\delta\right|
 \leq\sum_{\substack{n\geq3\\ n\ \mathrm{odd}}}
 \frac{(\pi/2)^n|\varepsilon|^{n-1}}{(n-1)!}
 =\frac{\pi}{2}\big[\cosh(\pi|\varepsilon|/2)-1\big]
 <0.01942\quad (|\varepsilon|\leq0.1).
\]
Direct quadrature at $\delta=2$ gives $\mathcal J_2\simeq0.55009$.
The amplitude derivative is therefore negative throughout this interval,
so the probability increases with the size of the error up to and
beyond the tabulated threshold $0.083$. The tolerances at the other
sampled sweep rates are determined by the outward search described
above.

For the curve in Fig.~1(b) of the article, we evaluate the curvature
by quadrature at 257 logarithmically spaced sweep rates. Pairing the two halves of the
integral on the displaced contour $u=x+\ii h_u$ gives the normalized
response in a form with no exponentially large or small prefactor,
\[
j_\delta=\sqrt{\chi/\PLZ}=
\int_0^\infty \operatorname{Re}\!
\left[\frac{\exp\{[\pi/2+\ii\Phi(u)]/\delta\}}{\cosh u}\right]\dd x,
\qquad \Phi(u)=u+\tfrac12\sinh(2u).
\]
To see why this quadrature is stable, use $0<h_u<\pi/2$ and $X(0)=d$.
The imaginary part of the phase is smallest at the midpoint,
\[
 \operatorname{Im}\Phi(x+\ii h_u)
 =h_u+\tfrac12\cosh(2x)\sin(2h_u)
 \geq\operatorname{Im}\Phi(\ii h_u)=\pi/2-2\delta d.
\]
Thus $|\exp\{[\pi/2+\ii\Phi(u)]/\delta\}|\leq e^{2d}$. Even for very
small $\delta$ we need never form $\PLZ$ in the denominator.
We integrate up to $x=T_u$ with the same $d$ and $T_u$ as in the
Radau calculation and set both quadrature tolerances to
$3\times10^{-13}$. Over the 18 sampled sweep rates the largest relative
difference in $\chi/\PLZ$ between this quadrature and the reduced
spinor equations at $\varepsilon=0$ is $1.15\times10^{-11}$ or less. At
$\delta=2$ the propagated surviving fraction at the curvature estimate
is $0.0099749946$ for the target $0.01$. The relative tolerance error
$\widehat\varepsilon_r/\varepsilon_r-1$ is $-0.12542\%$, whereas the
relative population deviation $R/r-1$ is $-0.25005\%$. Their ratio
is close to two because the population is quadratic in the gain error
to leading order.

\begin{table}[htb]
\centering
\caption{Gain tolerance at target fraction $r=0.01$. The slow-sweep inverse
expansion is shown for the sweep rates in the inset of the article's Fig.~1(b).
The last column is $100(\widehat{\varepsilon}_r/\varepsilon_r-1)$,
where $\varepsilon_r$ is found by propagation.}
\label{tab:settings}
\small
\begin{tabular}{rcccc}
\toprule
$\delta$ & Slow expansion (\%) & Curvature (\%) & Propagation (\%) & Relative error (\%)\\
\midrule
0.001 & 9.53938 & 9.53534 & 9.53944 & $-0.04289$ \\
0.005 & 9.51263 & 9.50884 & 9.51314 & $-0.04515$ \\
0.01 & 9.48875 & 9.48556 & 9.49003 & $-0.04712$ \\
0.02 & 9.45084 & 9.44931 & 9.45405 & $-0.05014$ \\
0.05 & 9.36458 & 9.36999 & 9.37530 & $-0.05662$ \\
0.1 & 9.25374 & 9.27418 & 9.28014 & $-0.06418$ \\
0.2 & \textemdash & 9.13498 & 9.14181 & $-0.07466$ \\
0.5 & \textemdash & 8.86761 & 8.87588 & $-0.09308$ \\
1 & \textemdash & 8.59972 & 8.60913 & $-0.10931$ \\
2 & \textemdash & 8.28843 & 8.29884 & $-0.12542$ \\
5 & \textemdash & 7.85383 & 7.86509 & $-0.14317$ \\
10 & \textemdash & 7.54380 & 7.55533 & $-0.15262$ \\
30 & \textemdash & 7.13544 & 7.14697 & $-0.16127$ \\
100 & \textemdash & 6.82307 & 6.83435 & $-0.16517$ \\
300 & \textemdash & 6.64163 & 6.65270 & $-0.16645$ \\
$10^3$ & \textemdash & 6.52128 & 6.53219 & $-0.16693$ \\
$10^4$ & \textemdash & 6.41642 & 6.42716 & $-0.16712$ \\
$10^5$ & \textemdash & 6.38220 & 6.39289 & $-0.16714$ \\
\bottomrule
\end{tabular}
\end{table}

The independent values of $R$ at each root and the propagation and
plotting scripts are available with the probability grid~\cite{flegel2026data}.

\newpage
\section{Linear response at zero gain}
\label{sec:weak-field}
Section~\ref{sec:curvature-uniform} treats small errors near $\eta=1$.
Here we calculate the slope $S(\delta)=(\partial R/\partial\eta)_{\eta=0}$
as the pulse is switched on. Following Appendix~C, we use Zener's bare
solution~\cite[pp.~699--700]{zener1932} for the outgoing diabatic
spinor $\psi_{\mathrm{out}}=(f_1,f_2)^T$, with the phase convention
$\mathcal T_{\mathrm{LZ}}=e^{-\pi/(2\delta)}$.

\subsection{Closing the perturbation integral}
For complex $\tau$ we continue $f_j(\tau)^*$ from the real axis as
$[f_j(\tau^*)]^*$, $j=1,2$. The numerator of the perturbation integral,
\[
 F(\tau)=[f_1(\tau^*)]^*f_2(-\tau)+[f_2(\tau^*)]^*f_1(-\tau),
\]
is entire. Since $F(-\tau^*)=F(\tau)^*$, it suffices to bound $F$
in the first quadrant. We split it at $\arg\tau=\pi/4$ to keep the
arguments of the Weber functions in the sector of validity of their
asymptotic expansions. As in Appendix~C, $k=1/(2\delta)$ and
$c_{\mathrm{W}}=2\sqrt{k}\,e^{\ii\pi/4}$.
For $\pi/4\leq\arg\tau\leq\pi/2$, both arguments $c_{\mathrm{W}}^*\tau$
and $-c_{\mathrm{W}}\tau$ lie in the sector $|\arg \xi_{\mathrm{W}}|\leq\pi/2$.
For fixed order $m$ the expansion
$D_m(\xi_{\mathrm{W}})=\xi_{\mathrm{W}}^m e^{-\xi_{\mathrm{W}}^2/4}[1+O(\xi_{\mathrm{W}}^{-2})]$ applies
\cite[Sec.~12.9]{DLMF}. The Gaussian factors cancel in each product
because $c_{\mathrm{W}}^2+(c_{\mathrm{W}}^*)^2=0$. In each product the real parts of
the two orders are $0$ and $-1$, giving $F=O(|\tau|^{-1})$.

For $0\leq\arg\tau\leq\pi/4$, expand the reflected wave in the two
outgoing bare solutions. Its real-axis overlap with $\psi_{\mathrm{out}}$ fixes the
first coefficient, giving
\[
 \sigma_z\psi_{\mathrm{out}}(-\tau)=\mathcal T_{\mathrm{LZ}}\psi_{\mathrm{out}}(\tau)
              +\mathcal T_\perp\binom{-[f_2(\tau^*)]^*}{[f_1(\tau^*)]^*},
\]
where $\mathcal T_\perp$ is constant. On the real axis the second spinor is the unit
solution orthogonal to $\psi_{\mathrm{out}}$. Analytic continuation gives the same decomposition
at complex $\tau$, so
\begin{align*}
 F(\tau)={}&\mathcal T_{\mathrm{LZ}}\bigl([f_2(\tau^*)]^*f_1(\tau)-[f_1(\tau^*)]^*f_2(\tau)\bigr)\\
            &-\mathcal T_\perp\bigl[f_1(\tau^*)^2+f_2(\tau^*)^2\bigr]^* .
\end{align*}
Now $c_{\mathrm{W}}\tau$ and $c_{\mathrm{W}}^*\tau$ are in the same sector of validity.
The mixed products have cancelling exponentials and the squared
terms carry $e^{\ii\tau^2/\delta}$, whose modulus is at most one here.
Thus $F=O(1)$ on the full upper semicircle at fixed $\delta$. The
integral of $F/(1+\tau^2)$ over the arc tends to zero, leaving the
real-axis integral equal to $\pi F(\ii)$. This fixes both the sign and
the factor of $\pi$ in the slope in Appendix~C.

\subsection{The first two terms for slow sweeps}
\begingroup
\setlength{\abovedisplayskip}{5pt plus 2pt minus 1pt}
\setlength{\belowdisplayskip}{5pt plus 2pt minus 1pt}
The residue at $\tau=\ii$ involves the bare spinor at $\tau=-\ii$.
For real $y$ set $\widetilde f_1(y)=f_1(-\ii y)$. The first spinor
equation gives $f_2(-\ii y)=\ii y\widetilde f_1-\delta\partial_y\widetilde f_1$,
so
\[
 \operatorname{Re}\!\left[f_1(-\ii y)^*f_2(-\ii y)\right]
   =-\frac{\delta}{2}\,\partial_y|\widetilde f_1(y)|^2.
\]
Eliminating $f_2$ and using Appendix~C gives
\begin{equation}
 \delta^2\partial_y^2 \widetilde f_1=(1-y^2+\ii\delta)\widetilde f_1,\qquad
 S(\delta)=\frac{\pi\delta}{\mathcal T_{\mathrm{LZ}}}
       \left.\frac{\dd |\widetilde f_1(y)|^2}{\dd y}\right|_{y=1}.
 \label{eq:imaginary-slope}
\end{equation}
The turning point $\sqrt{1+\ii\delta}=1+\ii\delta/2+O(\delta^2)$
lies only $O(\delta)$ from $y=1$. Balancing $\delta^2\partial_y^2$
against the linear variation of $1-y^2+\ii\delta$ gives a region of
width $O(\delta^{2/3})$. Thus $y=1$ lies inside the Airy region,
at a distance $O(\delta^{1/3})$ in units of its width.

Use Olver's Airy expansion for complex order and argument
\cite[Eqs.~(8.11) and (8.15)]{olver1959}. In his variables,
\[
 \mu_{\mathrm{W}}=\sqrt{1-\ii/\delta},\qquad t_{\mathrm{W}}=\frac{y}{\sqrt{1+\ii\delta}},\qquad
 \widetilde f_1=e^{-\pi/(8\delta)}D_{(\mu_{\mathrm{W}}^2-1)/2}(\sqrt{2}\,\mu_{\mathrm{W}} t_{\mathrm{W}}).
\]
Both square roots are principal. Define the Airy coordinate $\zeta$ and prefactor
$\phi_{\mathrm{Ai}}$ by continuation from $t_{\mathrm{W}}>1$,
\[
 \frac23\zeta^{3/2}=\int_1^{t_{\mathrm{W}}}\sqrt{x^2-1}\,\dd x,\qquad
 Z=\mu_{\mathrm{W}}^{4/3}\zeta,\qquad \phi_{\mathrm{Ai}}=\left(\frac{\zeta}{t_{\mathrm{W}}^2-1}\right)^{1/4}.
\]
Here $(\mu_{\mathrm{W}}^2-1)/2=-\ii k$ and
$\sqrt{2}\,\mu_{\mathrm{W}}t_{\mathrm{W}}=z_{\mathrm{W}}y$ with $z_{\mathrm{W}}$ as in
Appendix~C. For bounded $Z$ the outgoing solution has the form
$\widetilde f_1=C_\delta\phi_{\mathrm{Ai}}[\operatorname{Ai}(Z)+O(\delta^{4/3})]$.
The error inside the brackets has the same order after one derivative
with respect to $Z$. In this normalization Olver's prefactor is
\[
 C_\delta=2\sqrt{\pi}\,e^{-\pi/(8\delta)}\mu_{\mathrm{W}}^{1/3}
  2^{-(\mu_{\mathrm{W}}^2+1)/4}e^{-\mu_{\mathrm{W}}^2/4}\mu_{\mathrm{W}}^{(\mu_{\mathrm{W}}^2-1)/2}
  [1+O(\mu_{\mathrm{W}}^{-2})] .
\]
To track the exponential normalization, use
$\arg\mu_{\mathrm{W}}=-\tfrac12\arctan(1/\delta)=-\pi/4+\delta/2+O(\delta^3)$.
Then
\[
 |C_\delta|^2
 =2\pi|\mu_{\mathrm{W}}|^{2/3}
 \exp\!\left[-\frac{\pi}{4\delta}-\frac12+
                    \frac{\arg\mu_{\mathrm{W}}}{\delta}\right][1+O(\delta)]
 =2\pi\mathcal T_{\mathrm{LZ}}\delta^{-1/3}[1+O(\delta)].
\]
In Eq.~\eqref{eq:imaginary-slope} the bare amplitude cancels.
Differentiating the product at $y=1$ gives
\[
 S(\delta)=4\pi^2\delta^{2/3}\Big[
 \operatorname{Re}(\phi_{\mathrm{Ai}}^*\partial_y\phi_{\mathrm{Ai}})|\operatorname{Ai}(Z)|^2
 +|\phi_{\mathrm{Ai}}|^2\operatorname{Re}\!\left(
  \operatorname{Ai}(Z)^*\operatorname{Ai}'(Z)\,\partial_y Z\right)\Big]
 +O(\delta).
\]
To evaluate these two contributions, expand about $t_{\mathrm{W}}=1$,
\[
 \begin{aligned}
 \zeta&=2^{1/3}(t_{\mathrm{W}}-1)
 \left[1+\frac{t_{\mathrm{W}}-1}{10}+O((t_{\mathrm{W}}-1)^2)\right],\\
 \phi_{\mathrm{Ai}}&=2^{-1/6}
 \left[1-\frac{t_{\mathrm{W}}-1}{10}+O((t_{\mathrm{W}}-1)^2)\right].
 \end{aligned}
\]
At $y=1$ we have $t_{\mathrm{W}}-1=-\ii\delta/2+O(\delta^2)$, whence
\begin{align*}
 Z&=2^{-2/3}e^{-5\pi\ii/6}\delta^{1/3}+O(\delta^{4/3}),\\
 |\phi_{\mathrm{Ai}}|^2\partial_y Z&=e^{-\ii\pi/3}\delta^{-2/3}[1+O(\delta)],\qquad
 \operatorname{Re}(\phi_{\mathrm{Ai}}^*\,\partial_y\phi_{\mathrm{Ai}})
       =-2^{-1/3}/10+O(\delta).
\end{align*}
The Airy equation $\operatorname{Ai}''(Z)=Z\operatorname{Ai}(Z)$
gives
\[
 \operatorname{Ai}(Z)^*\operatorname{Ai}'(Z)
 =\operatorname{Ai}(0)\operatorname{Ai}'(0)
  +\operatorname{Ai}'(0)^2 Z^*
  +\tfrac12\operatorname{Ai}(0)^2 Z^2+O(|Z|^3).
\]
The leading term of $e^{-\ii\pi/3}Z^*$ is purely imaginary, so the
term of order $\delta^{1/3}$ drops out. At the next order
$e^{-\ii\pi/3}Z^2=2^{-4/3}\delta^{2/3}+O(\delta^{5/3})$.
This term and $\partial_y\phi_{\mathrm{Ai}}$ give the $1$ and $-2/5$,
respectively, in the expansion
\begin{align*}
 S(\delta)
 &=2\pi^2\operatorname{Ai}(0)\operatorname{Ai}'(0)
   +\frac{\pi^2\operatorname{Ai}(0)^2}{2^{1/3}}
      \left(1-\frac25\right)\delta^{2/3}+O(\delta)\\
 &=-\frac{\pi}{\sqrt3}+
    \frac{\pi^2}{5\cdot 6^{1/3}\Gamma(2/3)^2}\,\delta^{2/3}+O(\delta).
\end{align*}
\endgroup
Here $\operatorname{Ai}(0)=3^{-2/3}/\Gamma(2/3)$ and
$\operatorname{Ai}'(0)=-3^{-1/3}/\Gamma(1/3)$.
For comparison, near the bare sweep the two connection coefficients
in Sec.~\ref{sec:coefficients} satisfy
$A_0(1-\eta)=1-\pi\eta/(2\sqrt3)+O(\eta^2)$ and
$A_1(1-\eta)=K\eta/[6\Gamma(1/3)]+O(\eta^2)$.
The coefficients of $\eta$ in $A_0^2$ and $2A_0A_1$ are
$-\pi/\sqrt3$ and $K/[3\Gamma(1/3)]$, respectively. These are precisely
the two coefficients in $S(\delta)$. The Weber calculation also gives
the error $O(\delta)$ directly, without differentiating an asymptotic
remainder with respect to gain.

\subsection{Numerical check by varying the gain}
We differentiate the reduced equations of Sec.~\ref{sec:radau}
at fixed sweep rate and on the same contour. Write
$m_{11}=-4\ii k\cosh^2 u$, $m_{12}=\ii/(2\cosh u)$ and
$y_\pm^{(1)}=\left.\partial_\eta y_\pm\right|_{\eta=0}$.
With $y_\pm$ evaluated at zero gain and primes denoting
derivatives with respect to $x$, the equations are
\begin{align*}
 y_+'&=m_{11}y_++m_{12}y_-,&
 y_-'&=m_{12}y_+,\\
 (y_+^{(1)})'&=m_{11}y_+^{(1)}+m_{12}y_-^{(1)},&
 (y_-^{(1)})'&=m_{12}(y_+^{(1)}-2y_+).
\end{align*}
The last term comes from differentiating $\varepsilon^2=(1-\eta)^2$.
At $x=-T_u$ the four initial values are $(0,1,0,0)$.
At the midpoint $x=0$ define
$\mathcal B(\eta)=2e^{2d}\operatorname{Im}(y_+y_-^*)$, using the amplitudes
at gain $\eta$. Then
\[
 \left.\partial_\eta\mathcal B\right|_0
 =2e^{2d}\operatorname{Im}\big[y_+^{(1)}y_-^*+y_+(y_-^{(1)})^*\big].
\]
Since $R=(1-\eta)^2\mathcal B(\eta)^2$, the slope is
$S=2\mathcal B(0)[\left.\partial_\eta\mathcal B\right|_0-\mathcal B(0)]$.

For the Radau integration we used $T_u=8.5+\tfrac12\max(0,\log\delta)$,
$d=\min(0.73,\pi/(8\delta))$, and relative and absolute tolerances
$10^{-11}$ and $5\times10^{-14}$. A second run used an endpoint one
unit farther out, $d=\min(0.99,\pi/(6\delta))$, and tolerances
$3\times10^{-12}$ and $1.5\times10^{-14}$. Both runs used the
analytical Jacobian and a maximum step of $0.02$. We solved $X(0)=d$
for $\pi/2-h_u$ at 50 decimal digits and converted $\sin h_u$ and
$\cos h_u$ to double precision for propagation. At
$\delta=0.001,0.01,0.1,1,2,100$, the two runs each agree with the
Weber formula (C1) to within $10^{-12}$ in $S$ (absolute difference).
We evaluated the parabolic cylinder functions with \texttt{mpmath.pcfd}
at 62 decimal digits.

Table~\ref{tab:weak-slope} shows how the slope from propagation
resolves the slow-sweep correction. We computed the last column
before rounding $S$ because division by $\delta^{2/3}$ amplifies
roundoff. At $\delta=1$ we find
$S=-1.38265066$. For $\eta=0.01$ the linear prediction is
$R=0.98617349$ and propagation of the full equations gives
$R=0.98613607$.

\begin{table}[htb]
\centering
\caption{Slope at zero gain from the differentiated evolution equations.
The last column isolates the coefficient of the first slow-sweep
correction, whose analytical value is $0.59242450$.}
\label{tab:weak-slope}
\begin{tabular}{ccc}
\toprule
$\delta$ & $S(\delta)$ & $[S(\delta)+\pi/\sqrt3]/\delta^{2/3}$\\
\midrule
$10^{-2}$ & $-1.78674018$ & $0.58297247$\\
$10^{-3}$ & $-1.80789561$ & $0.59037517$\\
$10^{-4}$ & $-1.81252398$ & $0.59198241$\\
$10^{-5}$ & $-1.81352443$ & $0.59232922$\\
\bottomrule
\end{tabular}
\end{table}

\small
\setlength{\bibsep}{3pt plus 1pt minus 1pt}